\documentclass{aa}

\usepackage[T1]{fontenc}
\usepackage{graphicx}
\usepackage{amsmath,amssymb}
\usepackage{booktabs}
\usepackage{hyperref}
\hypersetup{hidelinks}
\usepackage{xspace}
\usepackage{multirow}
\usepackage{natbib}
\usepackage{xcolor}
\usepackage{placeins}

\newcommand{\plasticc}{PLAsTiCC\xspace}
\newcommand{\xai}{xAI\xspace}

\newcommand{\iou}{\mathrm{IoU}}

\begin{document}

\title{Calibrating intersection-over-union plausibility scores for explainable artificial intelligence}

\author{A.\ Pagliaro\inst{1,2,3}\thanks{E-mail: \texttt{antonio.pagliaro@inaf.it}}}

\institute{INAF -- Istituto di Astrofisica Spaziale e Fisica Cosmica, Via Ugo La Malfa 153, 90146 Palermo, Italy
\and ICSC -- Centro Nazionale di Ricerca in HPC, Big Data e Quantum Computing, 40121 Bologna, Italy
\and Istituto Nazionale di Fisica Nucleare, Sezione di Catania, Via Santa Sofia 64, 95123 Catania, Italy}

\date{Received XXX; accepted XXX}

\abstract{Expert-mask plausibility, the intersection-over-union ($\iou$) between the features an attribution selects and those an expert deems relevant, was one of the five axes of our transient-classification benchmark (Paper~I), which introduced chance, ceiling, and rescaled scores for it and noted that projected plausibility is sensitive to the projection. We develop both cautions into a calibration protocol. Chance and ceiling are derived in closed form as hypergeometric functions of the selected-set size, and extended to models whose attributions populate only part of the feature basis (a support-aware score). Two properties of the metric follow: the selected-set size is set by the sparsity of the attribution, so only the rescaled score is comparable across models; and the chance-relative verdict on a model can change with the binarisation percentile, documented on native-basis models on both surveys. A third effect belongs to the projection of time-series and image attributions onto the tabular basis: its slots differ in scale by up to four orders of magnitude and, at stringent thresholds, drive the selection to a sample-independent set of features (six on \plasticc), for every projected model and explainer. A per-slot rank standardisation removes this effect and reduces, while preserving in sign, the raw advantage of the time-series models over the tree models; it is not neutral, since it discounts preferences that are constant across samples, which we quantify with controls. On the ZTF Bright Transient Survey (two passbands, six models) both properties and the projection effect recur, and which models are above chance depends on which of two defensible expert masks is used. The results apply to any expert-mask $\iou$ metric with a per-sample percentile threshold.}

\keywords{methods: data analysis -- methods: statistical -- techniques: photometric -- stars: transients}

\maketitle

% =====================================================================
\section{Introduction}
\label{sec:intro}

Machine-learning classifiers are now central to the classification of astronomical transients \citep{narayan2018, carrasco-davis2021, forster2021}, and post-hoc attribution methods are increasingly used to explain them and other astronomical classifiers \citep[e.g.][]{kumaran2026}, alongside explainable-by-design alternatives \citep{mbouopda2026}. The first question asked of an explanation is usually whether it is \emph{plausible}: does it point at the quantities a domain expert would point at? The standard way to make the question quantitative is to encode expert knowledge as a binary mask over the input features, binarise the attribution, and compute the intersection-over-union ($\iou$) of the two sets. Variants of this construction appear in the ground-truth evaluation of image saliency \citep{arras2022, fresz2024}, in the localisation metrics of the Quantus toolkit \citep{hedstrom2023}, and in the expert-alignment scores of the FIX benchmark \citep{jin2025}. In astronomy it appears in our own benchmark for transient classification \citep[hereafter Paper~I]{pagliaro2026}.

Paper~I evaluated nine classifiers of the \plasticc dataset \citep{kessler2019, hloek2023} along five \xai axes and treated expert-mask plausibility as one of them. During production of that paper a chance baseline was added to the plausibility table. The baseline turned out to be model dependent: the permutation null of the metric ranged from 0.13 to 0.26 across the nine models. The reason is structural. The threshold that binarises an attribution is a percentile of that attribution's positive entries. The number of features selected is therefore set by the sparsity of the attribution, and sparsity is a property of the attribution method and of the model, not of the explanation quality. A tree-based model explained with TreeSHAP \citep{lundberg2020} over 60 features selects 30 of them at the median. A physics-informed model whose 41 native features populate 21 slots of the basis in the cached projections selects 11. Their chance levels differ, their highest reachable $\iou$ values differ, and a raw comparison of their scores compares numbers on different scales.

Paper~I introduced the chance and ceiling correction and the rescaled score; the present paper derives them in closed form, extends them to models of partial support, and identifies a second, independent source of scale dependence in the projection. None of the results is specific to astronomy. We separate two properties of the metric from one property of the projection. The metric: (a) the raw score produces ties and ordering changes between model families that disappear on rescaling, because chance and ceiling follow the sparsity of the attribution; (b) the chance-relative verdict on a model can change with the threshold. Paper~I reported the threshold dependence of the raw score (its Table~B.2) and accordingly restricted the reading of chance-normalised plausibility to the $p25$--$p50$ range; outside it, we are not aware of any use of the metric family that does so, and we document the dependence here on a native-basis model with no projection. The projection: (c) at stringent thresholds every model whose attribution is projected into the mask basis from a different representation collapses to a degenerate, sample-independent selection. This third effect has a precise cause and a simple remedy, and on \plasticc it is also the mechanism behind the threshold dependence that Paper~I observed. The remedy changes the size, not the sign, of the difference between projected and native models at the standard threshold.

The referee of Paper~I recommended considering further training sets. We do so here for the plausibility axis, on the ZTF Bright Transient Survey. Its two passbands make it a strongly different case from \plasticc's six, and therefore a demanding test of whether the three effects are properties of the metric and of the projection rather than of one dataset.

The main results of Sects.~\ref{sec:metric} to \ref{sec:protocol} are computed from the cached per-sample attributions of Paper~I, without retraining, and the scripts that produce them run in minutes on a laptop. Two controls require new attributions: the comparison across explainers (Appendix~\ref{app:explainers}, Table~\ref{tab:altexp}) and the reference scale from untrained networks (Appendix~\ref{app:nullref}, Table~\ref{tab:nullref}); both were computed on a single consumer GPU (NVIDIA RTX 4090) in minutes. The scripts are part of the public benchmark code, except those of the controls of Sect.~\ref{sec:fix} and the appendices, which will be added upon acceptance (see Data availability).

% =====================================================================
\section{The metric and where the scale enters}
\label{sec:metric}

\subsection{Definition}

Let $a \in \mathbb{R}^D$ be the attribution of one test sample in a $D$-dimensional feature basis and $M \subset \{1,\dots,D\}$ the expert mask, with $|M| = K$. The plausibility of Paper~I binarises $|a|$ at the $p$-th percentile of its \emph{positive} entries,
\begin{equation}
  A_p(a) = \{\, j : |a_j| \ge \mathrm{perc}_p(\{|a_i| : |a_i| > 0\}) \,\},
  \label{eq:select}
\end{equation}
and scores the sample by $\iou(A_p, M) = |A_p \cap M| / |A_p \cup M|$. The reported plausibility is the mean over test samples, at $p = 50$ (implementation details in Appendix~\ref{app:implementation}). For \plasticc, $D = 60$ (ten statistics of the light curve in each of six passbands) and $K = 21$.

\subsection{The selected-set size is a property of the attribution}
\label{sec:selsize}

Equation~(\ref{eq:select}) fixes $|A_p|$ to a fraction $(1 - p/100)$ of the \emph{non-zero} entries of $a$, rounded by ties. A dense attribution over 60 features therefore yields $|A_{50}| = 30$. An attribution with only 21 non-zero entries yields $|A_{50}| \approx 11$. Two quantities follow directly from $|A_p|$ and $K$, and neither involves the model's explanation quality:
\begin{align}
  \iou_{\rm ceil} &= \frac{\min(|A_p|, K)}{\max(|A_p|, K)}, \label{eq:ceil} \\
  \iou_{\rm chance} &= \mathbb{E}_\pi \big[\iou(A_p(\pi a), M)\big], \label{eq:chance}
\end{align}
where $\pi$ is a random permutation of the feature indices. The ceiling is the best $\iou$ any selection of that size can reach. The chance level is the expected $\iou$ of a selection of that size drawn without regard to the mask. Permuting $a$ preserves the exact multiset of attribution values, hence the exact $k = |A_p|$ including ties, and the expectation has a closed form. The number $X$ of mask features in a uniformly random $k$-subset of $D$ is hypergeometric, so
\begin{equation}
  \iou_{\rm chance} = \sum_{x=0}^{\min(k,K)} P_{\rm hyp}(x \mid D, K, k)\, \frac{x}{k + K - x},
  \label{eq:chance_exact}
\end{equation}
evaluated per sample at its own $k$ and averaged. Paper~I estimated Eq.~(\ref{eq:chance}) by 200 permutations per sample. We use Eq.~(\ref{eq:chance_exact}) throughout and have verified that the two agree to better than 0.002 for every model and threshold, with a Monte Carlo standard error below 0.001 at 200 permutations (Sect.~\ref{sec:uncertainty}). The closed form removes the Monte Carlo term from the error budget altogether.

The only $\iou$-based quantity that may be compared across models is the position of the observed score inside its own range,
\begin{equation}
  \iou_{\rm resc} = \frac{\iou_{\rm obs} - \iou_{\rm chance}}{\iou_{\rm ceil} - \iou_{\rm chance}},
  \label{eq:resc}
\end{equation}
which is zero at chance, one at the ceiling, and negative for a selection that avoids the mask. The form $(\mathrm{observed} - \mathrm{chance}) / (\mathrm{maximum} - \mathrm{chance})$ is that of the chance-corrected agreement measures: Cohen's $\kappa$ \citep{cohen1960}, the adjusted Rand index \citep{hubert1985}, and the adjusted mutual information \citep{vinh2010} all rescale an overlap statistic by its expectation under a permutation null and its attainable maximum, and Eq.~(\ref{eq:resc}) is the same construction applied to the $\iou$ of a selected set against a mask. Throughout, the three terms are means over test samples and the ratio is taken of the means; the mean of the per-sample ratios agrees with it to within 0.02 for every model. The denominator is the range the selection could span. It shrinks when $|A_p|$ is far from $K$ in either direction, since both chance and ceiling then fall together, and a rescaled score computed over a small range amplifies noise. We therefore report the range with the score and recommend flagging $\iou_{\rm resc}$ when the mean range is below 0.10, or when more than a small fraction of samples have a range below 0.05. In this paper the smallest mean range is 0.096 (Avocado at $p = 90$, three features selected against a 21-feature mask), which is the one flagged value; no sample of any model has a range below 0.05, and every range at $p = 50$ exceeds 0.20. The rescaled scores at the standard threshold are on solid ground, and those at $p = 90$ for the two physics-informed models are the ones to read with the most care. We also report the in-mask fraction $|A_p \cap M| / |A_p|$. Its random expectation is $K/D = 0.35$ regardless of $|A_p|$, which makes it a convenient second reading of the same information.

One choice in Eq.~(\ref{eq:chance}) deserves a remark. Some models do not populate the whole basis. The physics-informed models of Paper~I are aligned onto 21 or 16 of the 60 slots, and in Sect.~\ref{sec:ztf} a model trained on the per-band features alone has no entry in the cross-band slots. Permuting the full vector lets the null place the selected set anywhere in the basis, whereas the model can only select within its support. The two nulls answer different questions. The full-basis null asks whether the selection is more concentrated on the mask than a random selection of the same size drawn over the basis on which the mask is defined. A support-restricted null asks whether the model prefers mask features among those it has. We report both. The support-restricted chance follows from Eq.~(\ref{eq:chance_exact}) with $D$ and $K$ replaced by the support size $S$ and the number $K_S$ of mask features inside the support, and with the $K - K_S$ mask features outside the support added to the union. The support-restricted ceiling is $\min(k, K_S) / (k + K - \min(k, K_S))$. The support is the set of non-zero entries of the sample's attribution vector, evaluated per sample. For the LSTM and CNN1D it is 54 of the 60 slots on \plasticc and 17.9 of 20 on average on ZTF, for the CNN2D 56.7 slots on average on \plasticc and 18.1 on ZTF, and for the ViT the full basis (the slots that the projection leaves at zero are described in Sect.~\ref{sec:projection}). The two nulls therefore differ slightly for the projected models as well. The rescaled score formed from these two quantities is the \emph{support-aware} rescaled score, $\iou_{\rm resc}^{S}$. The two nulls coincide for models whose support is the full basis, which is the case for the two tree-based models and the ViT on \plasticc. Where they differ, the difference isolates the part of a raw score that comes from the support overlapping the mask, as opposed to a preference within the support.

\subsection{Projected attributions}
\label{sec:projection}

Four of the nine models of Paper~I (LSTM, CNN1D, CNN2D, ViT) do not consume the 60 tabular features. Their integrated-gradients attributions \citep{sundararajan2017} live on the raw light curve ($6 \times 256$) or on Gramian angular field images \citep[$6 \times 224^2$;][]{wang2015}, and they are \emph{projected} into the 60-dimensional basis before the mask is applied. The projection of Paper~I is hand designed, and differs between the two representations. For the time-series models it computes, per passband, ten statistics of the band's attribution profile and places each in the slot of the tabular feature it mirrors: the mean, standard deviation, range, and median of $|a|$ in the \texttt{mean}, \texttt{std}, \texttt{amplitude}, and \texttt{median} slots; the fraction of time steps with non-zero attribution in \texttt{n\_obs}; the absolute skewness and excess kurtosis of the signed profile (Fisher definitions, biased estimators) in \texttt{skewness} and \texttt{kurtosis}; the maximum of $|a|$ in \texttt{mean\_snr}; the absolute correlation between $|a|$ and the flux in \texttt{slope}; and the fraction of time steps above the mean of $|a|$ in \texttt{frac\_above\_mean}. For the image models it computes, per band, the mean, standard deviation, range, and median of the heatmap in the first four slots; the fraction of active pixels in \texttt{n\_obs}; a concentration index, one minus the normalised entropy of the heatmap, placed in \emph{both} the \texttt{skewness} and \texttt{kurtosis} slots, since a two-dimensional map does not separate the two moments; the maximum in \texttt{mean\_snr}; the excess of the main diagonal over the off-diagonal mean, a proxy for temporal evolution, in \texttt{slope}; and the fraction of pixels above the mean in \texttt{frac\_above\_mean}. Two slots are often zero. For the time-series models the median slot of every band is zero: the padded light curves have zero flux on most time steps (88\% on \plasticc, 93\% on ZTF), integrated gradients with a zero baseline assign zero attribution to a time step whose input equals the baseline, and the median of $|a|$ is therefore zero. In the projection code of Paper~I, the diagonality enters the slope slot only when the diagonal excess is positive; the slot is therefore zero whenever the attribution concentrates off the diagonal (55\% of band-samples on \plasticc and 89\% on ZTF, five seeds; on ZTF a further 0.6\% of band-samples, objects with no detection in one band, have every slot of that band at zero), which is the mechanism by which, as Paper~I noted (its Sect.~6.4), off-diagonal attribution lowers the projected plausibility of the CNN2D. One property of the projection is worth recording. Because the attribution profile of a time-series model reaches zero at padded time steps, its range equals its maximum, and the \texttt{amplitude} and \texttt{mean\_snr} slots carry the same value; in the $g$, $r$, and $i$ bands both are mask features, so a large peak enters the mask twice. For the image models the heatmap floor is not zero but of order $10^{-9}$ against maxima of $10^{-3}$ to $10^{-1}$, and the two slots are equal to within one part in $10^{5}$. The coincidence survives the rank standardisation of Sect.~\ref{sec:fix}, since identical values receive identical ranks, and is part of what the standardised scores of the time-series models measure. A check on a basis without the coincident slot is given in Sect.~\ref{sec:fix}. Paper~I noted that this projection is approximate by construction and that the plausibility of a projected model is a property of the mask--projection pair as much as of the model. Section~\ref{sec:collapse} identifies the mechanism: the slots are on different scales, which matters little at $p = 50$ and decides the selection at higher $p$.

% =====================================================================
\section{Data and models}
\label{sec:data}

We use the cached per-sample attributions of Paper~I: five random seeds; eight models with one 60-dimensional attribution vector per test sample, and the Ensemble. The models and their attribution methods are summarised in Table~\ref{tab:models}; the tree-based models are a Random Forest and XGBoost \citep{chen2016}, and the physics-informed ones Avocado \citep{boone2019} and ParSNIP \citep{boone2021}. Architectures, training, and the attribution set-up are described in Paper~I and are not repeated. The expert mask is the 21-feature mask of Paper~I: amplitude and standard deviation in all six bands, and slope, skewness, and mean signal-to-noise ratio in $g$, $r$, $i$. As there, we stress that it encodes a consensus of the classification literature on which observable proxies are diagnostic \citep{richards2011, narayan2018, boone2019}, not a set of physical parameters. Its role in this paper is instrumental. The findings below concern the behaviour of the metric for a \emph{fixed} mask. Chance and ceiling depend on its cardinality only; the selection that the projection collapses to does not depend on the mask at all, but the score it produces does.

\begin{table}
\caption{Models, attribution methods, and native bases.}
\label{tab:models}
\centering
\small
\setlength{\tabcolsep}{4pt}
\setlength{\tabcolsep}{3pt}
\begin{tabular}{llccc}
\toprule
Model & Attribution & Native basis & $N$ & $|A_{50}|$ \\
\midrule
Random Forest & TreeSHAP & 60 tabular & 1\,570 & 30.0 \\
XGBoost       & TreeSHAP & 60 tabular & 1\,570 & 30.0 \\
LSTM          & IG, proj. & $6 \times 256$ & 50 & 27.4 \\
CNN1D         & IG, proj. & $6 \times 256$ & 50 & 27.2 \\
CNN2D         & IG, proj. & $6 \times 224^2$ & 50 & 28.6 \\
ViT           & IG, proj. & $6 \times 224^2$ & 50 & 30.0 \\
Avocado       & TreeSHAP & 41, on 21 slots$^{a}$ & 50 & 11.0 \\
ParSNIP       & TreeSHAP & on 16 slots$^{a}$ & 50 & 10.4 \\
Ensemble      & weighted mean$^{b}$ & -- & -- & 29.4 \\
\bottomrule
\end{tabular}
\tablefoot{$N$: number of test objects with a cached attribution per seed (the full test set for the tree models; the 50-object subset of Paper~I for the others). $|A_{50}|$ is the mean number of features selected at the median threshold, five seeds. IG: integrated gradients, projected into the 60-feature basis. $^{(a)}$ Physics-informed features aligned onto the 60-feature basis by the mapping of Paper~I; the cached Avocado projections have 21 non-zero slots and the ParSNIP ones 16, and entries outside the alignment are zero and never selected. $^{(b)}$ The Ensemble plausibility of Paper~I is the coefficient-weighted mean of the six base-model scores, not the score of a reconstructed attribution. Its chance and ceiling are formed the same way.}
\end{table}

% =====================================================================
\section{Results on \plasticc}
\label{sec:results}

\subsection{Calibrated scores at the standard threshold}
\label{sec:calibrated}

Table~\ref{tab:calibration} reports the quantities of Sect.~\ref{sec:metric} at $p = 50$, averaged over five seeds. The observed column reproduces the published Table~5 of Paper~I to the third decimal for all nine models.

\begin{table}
\caption{Calibrated plausibility at $p = 50$, five seeds.}
\label{tab:calibration}
\centering
\small
\setlength{\tabcolsep}{3.5pt}
\setlength{\tabcolsep}{3pt}
\begin{tabular}{lcccccc}
\toprule
Model & Obs. & Chance & Ceil. & Resc. & Resc.$^S$ & In-mask \\
\midrule
Avocado       & 0.399 & 0.140 & 0.524 & $+0.67$ & $+0.36$ & 0.827 \\
CNN1D         & 0.398 & 0.249 & 0.771 & $+0.28$ & $+0.23$ & 0.503 \\
LSTM          & 0.381 & 0.250 & 0.767 & $+0.25$ & $+0.20$ & 0.486 \\
ParSNIP       & 0.215 & 0.133 & 0.493 & $+0.23$ & $-0.08$ & 0.516 \\
ViT           & 0.257 & 0.262 & 0.700 & $-0.01$ & $-0.01$ & 0.347 \\
Ensemble      & 0.250 & 0.259 & 0.715 & $-0.03$ & -- & 0.339 \\
Random Forest & 0.229 & 0.262 & 0.700 & $-0.08$ & $-0.08$ & 0.315 \\
XGBoost       & 0.224 & 0.262 & 0.700 & $-0.09$ & $-0.09$ & 0.310 \\
CNN2D         & 0.149 & 0.255 & 0.736 & $-0.22$ & $-0.25$ & 0.225 \\
\bottomrule
\end{tabular}
\tablefoot{Rows sorted by the rescaled score. Chance from Eq.~(\ref{eq:chance_exact}); ceiling from Eq.~(\ref{eq:ceil}). Resc.$^S$: support-aware rescaled score (support-restricted null and ceiling, Sect.~\ref{sec:selsize}). The random expectation of the in-mask fraction is $21/60 = 0.350$. Bootstrap 95\% intervals over test objects and the spread over seeds are given in Sect.~\ref{sec:uncertainty}.}
\end{table}

Three features of the table matter. First, the chance level spans a factor of two, from 0.133 (ParSNIP) to 0.262 (the dense tabular models), and the ceiling spans 0.49 to 0.77. These are not small corrections. Second, the raw column ranks Avocado and CNN1D as tied (0.399 against 0.398). The rescaled column separates them by a factor of 2.4 (0.67 against 0.28). Avocado's selection of 11 features cannot reach an $\iou$ above 0.52, and it sits two thirds of the way from chance to that ceiling. CNN1D's 27 features could reach 0.77, and they sit less than a third of the way. Third, five of the nine models are at or below chance. Their attributions, binarised at the median, are no more concentrated on the expert features than a random selection of the same size. For Random Forest and XGBoost this is the finding of Paper~I that their TreeSHAP rankings are led by \texttt{mean\_snr} and skewness, partly in bands outside the mask, while amplitude and standard deviation, which make up most of the mask, rank low. For CNN2D the negative value will be revisited in Sect.~\ref{sec:collapse}.

The in-mask column tells the same story without any reference to $\iou$. Avocado places 83\% of its selected features inside the mask, CNN1D and LSTM about half, and the tabular models about 31\%. The random expectation is 35\%.

The support-aware column adds one distinction. For the three models whose support is the full basis (the two tree-based models and the ViT) it equals the full-basis score, as it must; for the other projected models the two differ slightly, through the slots their projection leaves at zero. For the two physics-informed models it separates the two sources of a high raw score. Avocado's 21 aligned slots overlap the mask heavily, so part of its $+0.67$ is structural. Within its support it still prefers the mask features, at $+0.36$. ParSNIP's $+0.23$, on the other hand, comes entirely from the overlap of its 16 aligned slots with the mask. Within its support it selects mask features slightly less often than a random selection would ($-0.08$). Which of the two scores is the relevant one depends on the question. A user who asks whether ParSNIP's attributions point at expert features over the full basis gets $+0.23$, and it is a correct answer. A user who asks whether ParSNIP prefers expert features among the ones it computes gets $-0.08$, and that is also correct. The raw metric gives neither, and reports 0.215.

\subsection{Threshold sensitivity}
\label{sec:threshold}

\begin{figure*}
\centering
\includegraphics[width=\textwidth]{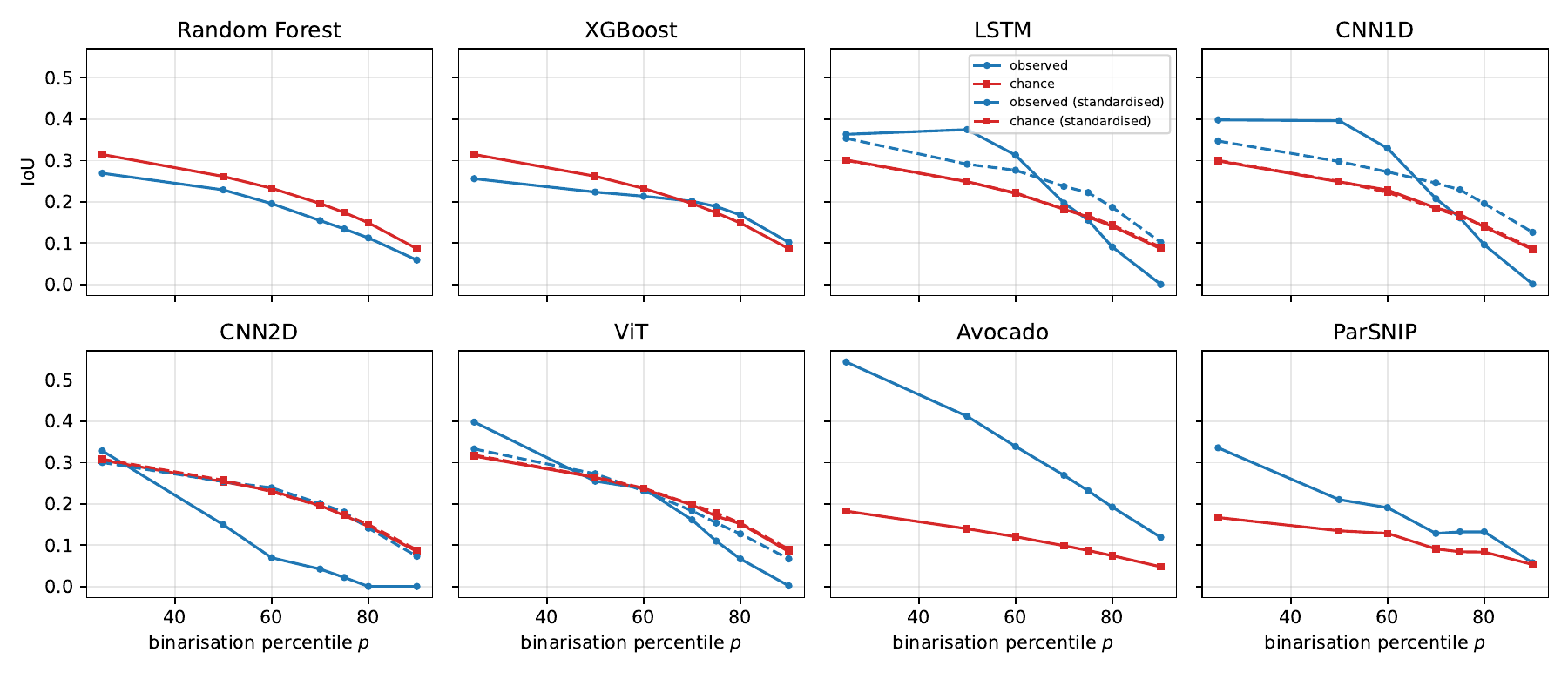}
\caption{Observed plausibility (blue) and its permutation chance level (red) as a function of the binarisation percentile $p$, seed 42, on the cached attribution set of each model ($N$ in Table~\ref{tab:models}). Dashed lines: the same after the per-slot standardisation of Sect.~\ref{sec:fix} (projected models only; the other four are unaffected). A model is above chance where the blue curve lies above the red one.}
\label{fig:sweep}
\end{figure*}

Paper~I reported the threshold dependence of the raw score (its Table~B.2); outside it, we are not aware of any use of the metric family that does so. Figure~\ref{fig:sweep} sweeps $p$ from 25 to 90 for the eight base models on seed 42, on the cached attribution set of each model (Table~\ref{tab:models}), and plots the observed score against its own chance level. Table~\ref{tab:sweep} (Appendix~\ref{app:cuts}) lists three cuts.

Two effects are visible. The chance-relative ordering of the tree-based and time-series families changes between $p = 50$ and $p = 75$. At the median, LSTM and CNN1D are well above chance and XGBoost is below it. At the upper quartile, XGBoost rises slightly above its chance level (0.189 against 0.173, a rescaled $+0.03$) while LSTM and CNN1D fall to or below theirs; XGBoost is a native-basis model, so this change of verdict involves no projection. Both thresholds are defensible choices, and a practitioner who chose $p = 75$ instead of $p = 50$ would reach a different verdict on which family is above chance. This is the dependence that led Paper~I to restrict the reading of chance-normalised plausibility to the $p25$--$p50$ range; Sect.~\ref{sec:fix} identifies its mechanism on \plasticc. Only the two physics-informed models remain above chance at every threshold.

The second effect is the behaviour at $p = 90$. There the four projected models reach an $\iou$ of exactly zero (LSTM, CNN2D) or 0.001 (CNN1D, ViT), against a chance level of 0.085. An $\iou$ of zero means that the six features selected lie entirely outside the mask, in every test sample. This is too regular to be a property of the models. Section~\ref{sec:collapse} shows that it is not.

\subsection{The collapse at stringent thresholds}
\label{sec:collapse}

\begin{figure*}
\centering
\includegraphics[width=\textwidth]{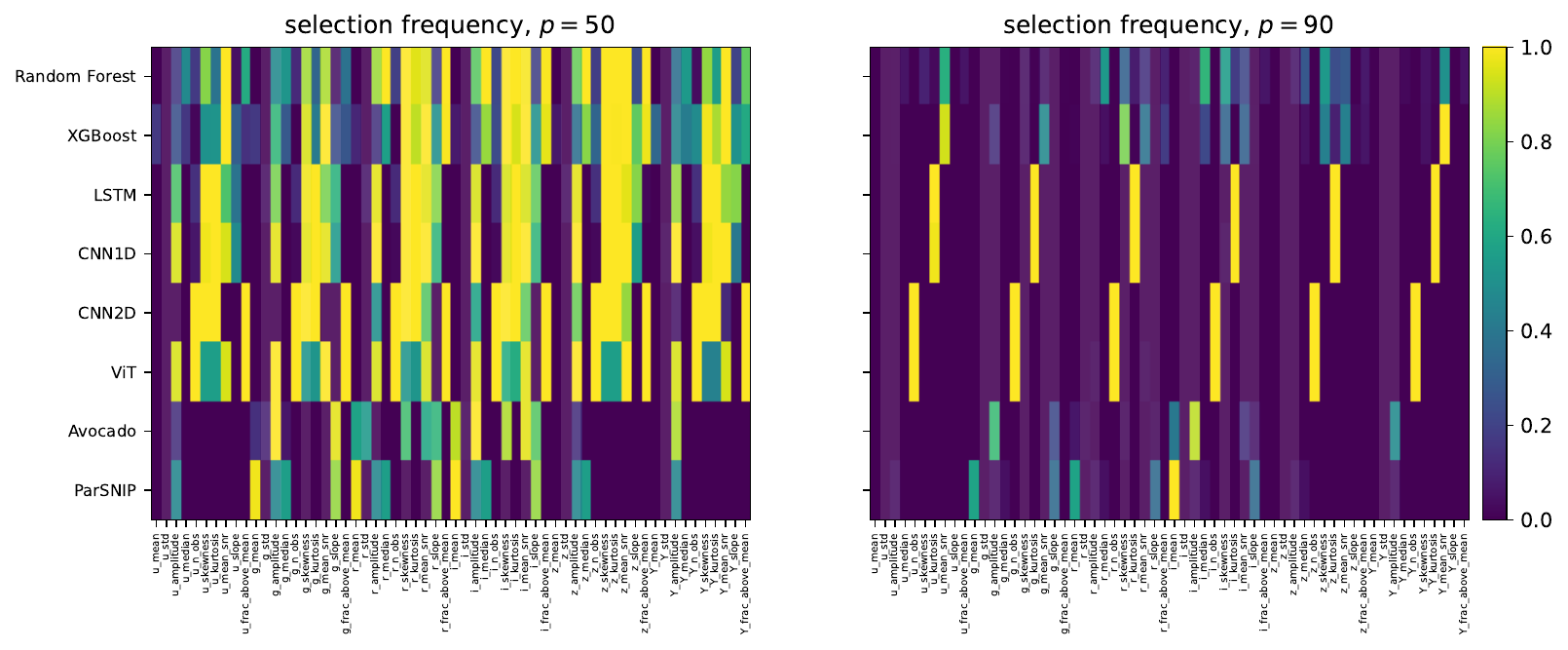}
\caption{Fraction of test samples in which each of the 60 features enters the selected set $A_p$, at $p = 50$ (left) and $p = 90$ (right), seed 42, raw projection. Lightly shaded columns are the 21 mask features. At $p = 90$ the four projected models each select the same six features in every sample: the six kurtosis slots (LSTM, CNN1D) or the six \texttt{n\_obs} slots (CNN2D, ViT).}
\label{fig:freq}
\end{figure*}

Figure~\ref{fig:freq} shows, for each model, how often each of the 60 features enters the selected set at $p = 50$ and $p = 90$. At $p = 90$ the four projected models each select exactly six features with frequency 1.00, and every other feature with frequency below 0.02. For LSTM and CNN1D the six are the kurtosis slots of the six passbands. For CNN2D and ViT they are the six \texttt{n\_obs} slots. Neither statistic is in the mask. The selection is the same in every sample, which rules out any explanation in terms of what the models attend to.

\begin{figure}
\centering
\includegraphics[width=\columnwidth]{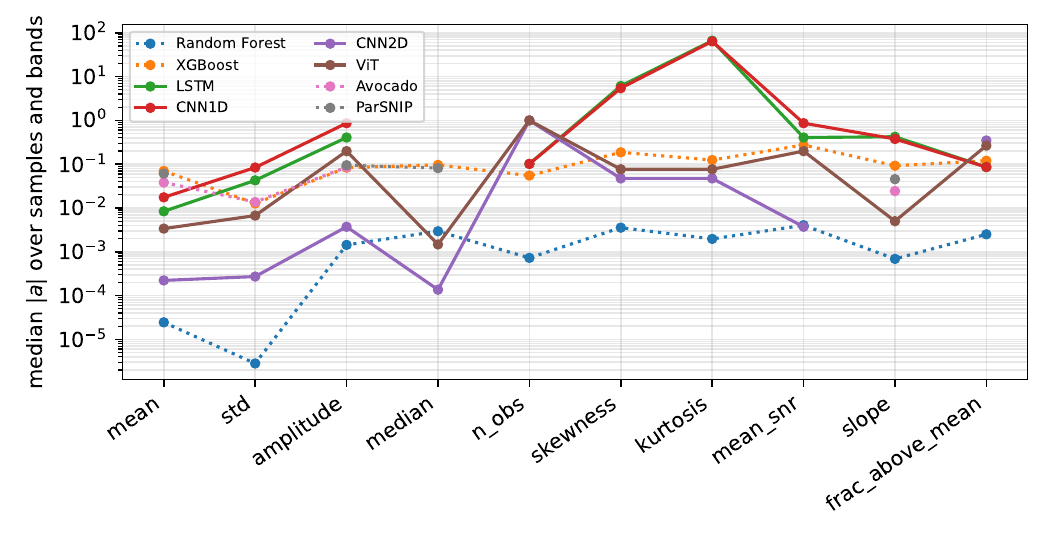}
\caption{Median absolute attribution in each of the ten statistical slots of the 60-feature basis, over samples and passbands, seed 42. Solid lines: models whose attributions are projected into the basis; dotted: models whose attributions are native to it. The projected slots span four orders of magnitude within one model.}
\label{fig:scale}
\end{figure}

The cause is in the projection of Sect.~\ref{sec:projection}. The ten statistics placed in the ten slots of each passband are on different scales. Figure~\ref{fig:scale} plots the median absolute value of each slot over samples and bands. For LSTM the mean slot is $8 \times 10^{-3}$ and the kurtosis slot is 66. The kurtosis of a signed attribution profile is bounded only by the number of time steps, and for the peaked profiles that integrated gradients produce on a light curve it is large. For the two image models the \texttt{n\_obs} slot, defined as the fraction of pixels with non-zero attribution, is exactly 1.00 because the attribution of a $224^2$ image is dense. Their mean slot is $2 \times 10^{-4}$. Equation~(\ref{eq:select}) thresholds these mixed-scale values as if they were commensurable. At $p = 50$ the threshold falls low enough that the small-scale slots still enter the selection, and the scale effect is diluted. At $p = 90$ only the six largest values survive, and they are, by construction, the six copies of the largest-scale slot. The native-basis models (tree-based, Avocado, ParSNIP) have TreeSHAP attributions on a single scale and show no such degeneracy. Their $p = 90$ selections vary across samples and stay near or above chance.

The two \emph{negative} rescaled values in Table~\ref{tab:calibration} that are hardest to interpret are CNN2D at $-0.22$ and, to a lesser extent, ViT. Both are image models, and their projection is dominated by the \texttt{n\_obs} and \texttt{frac\_above\_mean} slots already at $p = 50$ (Fig.~\ref{fig:freq}, left). Paper~I read CNN2D's low plausibility as the projection penalising off-diagonal Gramian attributions. The present analysis shows that a scale effect is superposed on that.

\subsection{Per-slot standardisation}
\label{sec:fix}

The problem is one of commensurability, and the remedy is to make the slots commensurable before thresholding. We replace each projected value by its rank within its slot, over all test samples and bands of the model, scaled to $(0, 1]$, with tied values receiving their mid-rank. Zeros remain zero. After this transformation every slot has the same marginal distribution. The tie convention matters for one case. The \texttt{n\_obs} slot of the two image models is exactly 1.00 in every sample, because a $224^2$ attribution is dense; a constant slot carries no information, and the mid-rank places it at 0.5, where it can neither dominate nor be excluded. A convention that assigns tied values their maximum rank would instead put the constant slot at the top of every sample and reproduce the collapse it is meant to remove. Equation~(\ref{eq:select}) then selects on the basis of how unusual a value is for its statistic, rather than how large its statistic happens to be. The native-basis models are left unchanged, since their attributions are on one scale already.

The ranks are computed on the test set because that is where the attributions are; the map uses no labels and no model outputs other than the attributions themselves, so there is nothing to leak. A prospective deployment would define the map on a reference set and apply it to new objects. Defining the ranks on a random half of the test objects and applying them to the other half changes the rescaled scores by at most 0.06, and a quantile map gives identical selections; $z$-score and robust scalings keep part of the collapse for the image models (Appendix~\ref{app:explainers}). The collapse occurs, and rank standardisation removes it, for all four models under integrated gradients, GradientSHAP, and SmoothGrad; the raw $p = 50$ advantage of the time-series models is large only with integrated gradients, and after standardisation the three explainers agree on $+0.03$ to $+0.09$ (Appendix~\ref{app:explainers}).

Table~\ref{tab:standardised} gives the calibrated scores after standardisation, five seeds. The dashed curves in Fig.~\ref{fig:sweep} show the sweep.

\begin{table}
\caption{Calibrated plausibility at $p = 50$ after per-slot standardisation of the projected attributions, five seeds.}
\label{tab:standardised}
\centering
\small
\setlength{\tabcolsep}{3.5pt}
\begin{tabular}{lccccc}
\toprule
Model & Obs. & Chance & Ceil. & Resc. & In-mask \\
\midrule
LSTM   & 0.303 & 0.249 & 0.773 & $+0.10$ & 0.404 \\
CNN1D  & 0.296 & 0.250 & 0.771 & $+0.09$ & 0.398 \\
ViT    & 0.276 & 0.265 & 0.686 & $+0.03$ & 0.352 \\
CNN2D  & 0.254 & 0.259 & 0.718 & $-0.01$ & 0.342 \\
\midrule
Ensemble & 0.247 & 0.260 & 0.713 & $-0.03$ & 0.335 \\
\bottomrule
\end{tabular}
\tablefoot{The five native-basis models are unchanged from Table~\ref{tab:calibration}. The Ensemble row changes only through its four projected members.}
\end{table}

Three things happen. The $p = 90$ collapse disappears. The selected features vary across samples, LSTM and CNN1D are above chance at every threshold, and the two image models are within 0.03 of their chance level in raw $\iou$ at $p = 90$ (within 0.07 in rescaled units) instead of at zero (Table~\ref{tab:sweep_std}, Appendix~\ref{app:cuts}). The $p = 75$ ordering change of Sect.~\ref{sec:threshold} disappears with it. LSTM and CNN1D remain above chance at $p = 75$ (0.222 and 0.229 against 0.166 and 0.164). This identifies the mechanism behind the threshold dependence noted in Paper~I, which accordingly restricted the reading of chance-normalised plausibility to $p25$--$p50$. And at the standard threshold the margin of the two time-series models shrinks. LSTM drops from 0.381 to 0.303 and CNN1D from 0.398 to 0.296, while CNN2D rises from 0.149 to 0.254. All four projected models now sit within 0.10 of their chance level in rescaled units, with in-mask fractions of 0.34 to 0.40 against a random expectation of 0.35.

The last point refines a finding of Paper~I. There, deep-learning models on raw light curves were found to align better with the expert mask than tree-based models, with the caveat that projected plausibility is sensitive to the projection. The present analysis quantifies that sensitivity. The ordering survives standardisation ($+0.10$ against $-0.08$ in rescaled units, 0.30 against 0.23 in raw units); its magnitude depends on whether the projected slots are compared on their native scales or on a common one. Part of the raw margin comes from the largest-scale slots of the projection (amplitude, maximum, standard deviation), which map onto mask features (Sect.~\ref{sec:projection}). To check how much of this rests on the coincident slots of Sect.~\ref{sec:projection}, we repeated the calibration on a reduced basis from which the \texttt{mean\_snr} slot is removed for every model, from the attribution, the basis, and the mask alike ($D = 54$ and $K = 18$ on \plasticc, $D = 18$ and $K = 8$ under ZTF Mask~A), with the rank standardisation computed on the full basis before the removal. The slot has to leave the mask as well as the basis: setting it to zero instead would leave mask features that the full-basis null can still draw and the model cannot, which is the support effect of Sect.~\ref{sec:selsize}. On the reduced basis the standardised scores of the time-series models change by at most 0.03 ($+0.09$ for both on \plasticc; $+0.11$ and $+0.08$ under ZTF Mask~A, Sect.~\ref{sec:ztf}), while the tree-based models fall by 0.05 to 0.07 ($-0.13$ and $-0.16$ on \plasticc; $+0.04$ for XGBoost-min under ZTF Mask~A), and no other full-basis rescaled score moves by more than 0.09 (the raw LSTM and CNN2D under ZTF Mask~B). The coincidence is therefore not the source of the margin of the time-series models over the tree-based ones, and no ordering discussed in this paper depends on it. The sanity-check results of Paper~I for the LSTM and CNN1D attributions are measured on the raw representation, involve no projection, and are unaffected.

\paragraph{What the standardisation removes.} Rank standardisation is not neutral, and it is worth stating what it costs. Ranking a slot over samples gives every slot the same marginal distribution, so a preference for one statistic that is \emph{constant} across samples cannot survive it: the standardised score measures only how a sample's value in a slot compares with the other samples' values in the same slot, pooled over bands. We quantified this with two controls, both from the cached attributions. First, applying the same standardisation to the native-basis models, where no projection is involved, moves the tree models from $-0.08$ and $-0.09$ to $-0.03$ at $p = 50$, keeps Avocado well above chance ($+0.67 \to +0.50$), and raises ParSNIP ($+0.23 \to +0.36$); the native models do not collapse to chance, but the compression of the tree models shows that some sample-independent structure is lost. Second, multiplying the mask slots of the CNN1D projection by a constant factor in every sample, an injected preference that a faithful metric should detect, raises the raw rescaled score from $+0.28$ to $+0.69$ at a factor of 20, and raises the standardised score from $+0.09$ to $+0.31$ only because the ranks are pooled over bands and the mask favours $g$, $r$, $i$: with ranks taken within each band and statistic, the standardised score stays at $+0.07$ whatever the factor. The standardised score is therefore conservative: it discounts preferences that are constant across samples together with the scale differences. The raw score is not a bound in either direction, since a constant large-scale slot can push it up (the kurtosis slot of the time-series models) or down (the \texttt{n\_obs} slot of the image models). A reference scale from untrained copies of each architecture, which keeps preferences constant across samples, is reported in Appendix~\ref{app:nullref}: for the time-series models it agrees with the rank to within 0.1 at $p = 50$ under both normalisations considered, while for the image models its sign depends on the normalisation. Under one of them the ordering tracks the sanity checks of Paper~I, consistent with its caution (its Sect.~6.4) that the low raw plausibility of the Gramian-angular-field models reflects the projection; the slope-slot mechanism of Sect.~\ref{sec:projection} supports that caution independently of any normalisation.

\subsection{Uncertainty and a threshold-free summary}
\label{sec:uncertainty}

\paragraph{Uncertainty.} Three sources enter a calibrated score: the Monte Carlo error of the chance estimate, the finite test sample, and the training seed. The first is now zero, since Eq.~(\ref{eq:chance_exact}) is exact. For the record, the 200-permutation estimator of Paper~I agreed with the closed form to within 0.002 for every model at $p = 50$ and $p = 90$, with a standard error of at most 0.0007 (CNN1D, $p = 50$), so no conclusion of Paper~I was affected by it. The second we quantify by a bootstrap over test objects at seed 42. The 95\% intervals of the rescaled score at $p = 50$ have half-widths of 0.01 to 0.02 for seven of the nine models. They are wider for the two physics-informed models, whose attribution sets have 50 objects (Table~\ref{tab:models}): $[+0.68, +0.74]$ for Avocado and $[+0.12, +0.29]$ for ParSNIP. The four projected models also have 50-object sets, but their per-object scores vary less. The third is the spread over the five seeds, at most 0.03 (Avocado) and 0.02 (ParSNIP). Restricted to the 50-object subset of the other models, the tree models change by at most 0.01, so the comparison across families does not depend on the different object sets. No ordering discussed in this paper depends on a difference smaller than these intervals. At $p = 75$ the intervals are of the same size, and the ordering change of Sect.~\ref{sec:threshold} (XGBoost at $+0.03$ against LSTM and CNN1D at or below zero, raw projection) is marginally outside them.

\paragraph{A threshold-free summary.} A reader who wants one number rather than a curve can average the rescaled score over the threshold range. Table~\ref{tab:aucp} gives the mean of $\iou_{\rm resc}$ over $p \in \{25, 50, 60, 70, 75, 80, 90\}$. Because each term is already rescaled to its own chance-to-ceiling range, the average is comparable across models by construction. It preserves the ordering of Table~\ref{tab:calibration} at $p = 50$, penalises the raw projected models for their collapse at high $p$, and places all four standardised projected models within 0.13 of chance, which is the intended behaviour. We recommend reporting it alongside the curve, not instead of it.

\begin{table}
\caption{Mean rescaled plausibility over $p \in [25, 90]$, five seeds.}
\label{tab:aucp}
\centering
\small
\setlength{\tabcolsep}{4pt}
\begin{tabular}{lcc}
\toprule
Model & Raw projection & Rank standardised \\
\midrule
Avocado       & $+0.67 \pm 0.04$ & -- \\
ParSNIP       & $+0.18 \pm 0.09$ & -- \\
CNN1D         & $+0.06 \pm 0.01$ & $+0.13 \pm 0.02$ \\
LSTM          & $+0.03 \pm 0.01$ & $+0.11 \pm 0.01$ \\
ViT           & $-0.03 \pm 0.01$ & $+0.00 \pm 0.01$ \\
XGBoost       & $-0.05 \pm 0.00$ & -- \\
Random Forest & $-0.11 \pm 0.01$ & -- \\
CNN2D         & $-0.24 \pm 0.00$ & $-0.02 \pm 0.01$ \\
\bottomrule
\end{tabular}
\tablefoot{Mean $\pm$ standard deviation over seeds, unweighted over the grid $p \in \{25, 50, 60, 70, 75, 80, 90\}$, which samples the upper half of the range more densely than the lower; a uniform grid would weight the median region more. The Avocado term at $p = 90$ is the one flagged by the range rule of Sect.~\ref{sec:selsize}; excluding it leaves the Avocado mean at $+0.67$. The native-basis models have no projection and appear in the first column only.}
\end{table}

Neither a fixed selected-set size nor a global percentile removes the dependence of chance and ceiling on the sparsity of the support (Appendix~\ref{app:binarisations}). The complexity axis of Paper~I has a normalisation that depends on sparsity in the same way; Appendix~\ref{app:complexity} quantifies it, consistently with the recommendation of Paper~I to compare representations through $C_{\rm band}$.

% =====================================================================
\section{A calibrated plausibility protocol}
\label{sec:protocol}

The results above reduce to four rules for anyone computing an expert-mask $\iou$ with a per-sample percentile threshold.

\begin{enumerate}
\item \textbf{Report the selected-set size.} $|A_p|$ per model is the single number that makes the others interpretable. Table~\ref{tab:models} is the cheapest addition to any plausibility table.
\item \textbf{Report chance and ceiling, and compare rescaled scores only.} Both follow in closed form from $|A_p|$, $K$, and $D$ (Eqs.~\ref{eq:ceil} and \ref{eq:chance_exact}), evaluated per sample so that ties are respected. Equation~(\ref{eq:resc}) is then the only $\iou$-based cross-model quantity. Where models differ in support, report the support-aware score as well, and say which question each answers.
\item \textbf{Sweep the threshold.} A plausibility claimed at one $p$ that reverses at another is not a claim about the model. The dependence is a property of the metric even without any projection: on ZTF a native-basis model is at chance at $p = 50$ and above it at $p = 75$ and $p = 90$ (Sect.~\ref{sec:ztf}), and the same holds for XGBoost on \plasticc (Sect.~\ref{sec:threshold}). A curve like Fig.~\ref{fig:sweep}, with its chance level, costs seconds and should accompany any headline number.
\item \textbf{Standardise projected attributions per slot before thresholding.} Any projection that fills the mask basis with statistics of heterogeneous scale is subject to the collapse of Sect.~\ref{sec:collapse}. Rank standardisation within slot removes it. A projection whose slots are on one scale by construction, or a learned alignment between attribution spaces, would remove the need for the rule.
\end{enumerate}

The analysis scripts implementing these rules (\texttt{scripts/plausibility\_calibration.py} and \texttt{scripts/paper2\_analysis.py} in the benchmark repository) verify themselves against the published values on every run and depend only on cached attributions.

% =====================================================================
\section{Validation on a second survey: ZTF Bright Transient Survey}
\label{sec:ztf}

\subsection{Rationale and data}
\label{sec:ztf_data}

The Bright Transient Survey \citep[BTS;][]{fremling2020, perley2020} of the Zwicky Transient Facility \citep{bellm2019, masci2019} provides spectroscopically classified light curves in two passbands, $g$ and $r$. Two bands against \plasticc's six make it a strongly different instantiation of the plausibility axis. It is therefore a demanding test of whether the effects of Sect.~\ref{sec:results} are properties of the metric and of the projection rather than of one dataset. We use the public BTS catalogue (7\,180 transients with a quality flag, spectroscopic type and redshift) and the ZTF difference-photometry detections of each object from the ALeRCE broker \citep{forster2021}, positive detections only, in $g$ and $r$ (details in Appendix~\ref{app:implementation}). Types are grouped into five classes: SN~Ia (all Ia subtypes and Iax), SN~II (II, IIP, IIn, II-pec), SN~Ib/c (Ib, Ic, Ic-BL, IIb, Ibn, Icn), SLSN (I and II), and TDE. We drop 48 objects of other types (novae, luminous red novae, luminous blue variables, and similar), 14 without a numeric redshift, and 537 with fewer than five positive $r$-band detections. The remaining 6\,581 objects, 74\% of them SN~Ia, are split 70/10/20 with stratification (Table~\ref{tab:ztf_data}, Appendix~\ref{app:implementation}); the majority-class accuracy on the test set is 0.743. The light curves are packed and normalised exactly as in Paper~I, with two passbands in place of six.

\subsection{Two expert masks}
\label{sec:ztf_masks}

Chance and ceiling depend only on $|A_p|$, $K$, and $D$. The calibrated metric therefore allows a question that Paper~I could not ask: does the set of models that come out above chance depend on the mask? We define two masks of different provenance and evaluate every model against both.

\paragraph{Mask A (minimal).} The ten per-band statistics of Paper~I in $g$ and $r$ give a basis of $D = 20$. Applying the rule of Paper~I literally selects $K = 10$: amplitude and standard deviation in every band, and slope, skewness, and mean signal-to-noise ratio in the well-sampled bands, which for ZTF are both. This is a controlled replica. The only change with respect to \plasticc is the number of passbands. The mask ratio $K/D$ rises from 0.35 to 0.50, which by itself raises every chance level and ceiling. That alone is a first illustration of why the raw score cannot be carried across datasets.

\paragraph{Mask B (BTS).} The BTS classification papers separate the main transient classes by colour at peak, colour evolution, rise and fade time, and peak luminosity \citep{perley2020}. We append six cross-band and timescale features to the basis ($D = 26$): the $g - r$ colour at $r$-band peak, its time derivative, the rise time from first detection to $r$ peak, the fade time from peak to last detection, the apparent $r$ magnitude at peak, and the width above half peak. The mask keeps the per-band core of Mask~A that a classifier reads off a light curve first (amplitude, standard deviation, and slope in both bands) and adds the first five of the new features. This gives $K = 11$ and $K/D = 0.42$. Two statistics of Mask~A are dropped in both bands: skewness, superseded by the explicit rise--fade asymmetry, and mean signal-to-noise ratio, which carries selection rather than physics because BTS selects transients by apparent magnitude ($m < 19$ in $g$ or $r$, spectroscopically 93\% complete at $m < 18.5$; \citealt{perley2020}). Of the six new features, the half-peak width is left out of the mask as redundant with rise plus fade. The peak magnitude is the apparent one for the flux-only models, which by design of Paper~I receive no redshift. The redshift-aware model receives in addition the absolute magnitude from the BTS spectroscopic redshift, which takes the place of the apparent one in its mask ($K = 11$, $D = 27$). This keeps the flux-only against redshift-aware dichotomy of Paper~I as a declared experimental axis, rather than letting it enter through the mask.

For models whose attributions are projected from the light curve, the six cross-band slots have no counterpart in the projection of Sect.~\ref{sec:projection} and are left at zero. Such a model can never select them. Its ceiling under Mask~B is lowered accordingly by Eq.~(\ref{eq:ceil}), and the rescaled score accounts for this without further assumptions. We prefer this to inventing proxies, which would reopen the commensurability problem that Sect.~\ref{sec:collapse} is about.

\subsection{Models}

The purpose is to test whether the three effects recur, not to rank classifiers. We therefore train the smallest set of models that spans the relevant cases: a dense tabular model with a native basis, a model whose attributions must be projected, and a redshift-aware model. All use the architectures and hyperparameters of Paper~I unless stated.

\begin{itemize}
\item \textbf{XGBoost-min}: the 20 per-band features (basis of Mask~A).
\item \textbf{XGBoost-bts}: the 26 features of the Mask~B basis.
\item \textbf{XGBoost-z}: the 27 features including the absolute peak magnitude; the only redshift-aware model.
\item \textbf{CNN1D}: the one-dimensional convolutional network of Paper~I on the $(2, 256)$ normalised light curve, with integrated gradients projected onto the 20 per-band slots.
\item \textbf{LSTM}: the bidirectional recurrent network of Paper~I on the same input, added to test whether the conclusions for projected attributions depend on one architecture.
\item \textbf{CNN2D}: the two-dimensional convolutional network of Paper~I on $2 \times 224^2$ Gramian angular summation field images of the same light curves, with integrated gradients projected by the image map of Sect.~\ref{sec:projection}. It is included because, on \plasticc, it is the projected model whose attributions pass the sanity checks.
\end{itemize}

The tree models are trained with balanced class weights. The same weights drive the CNN1D to the minority classes and below the majority-class accuracy. It is therefore trained with square-root-balanced weights, learning rate $3 \times 10^{-4}$, no weight decay, dropout 0.5, and restoration of the best-validation-loss weights at early stopping, a configuration selected on the validation set among 16 candidates (Appendix~\ref{app:implementation}). The LSTM and the CNN2D use the same training recipe. Attributions are TreeSHAP for the tree models and integrated gradients for the three deep models, on all 1\,317 test objects. Five seeds are run. The tree models are deterministic at fixed data (no subsampling), so their seed spread is zero. Classification metrics are given in Table~\ref{tab:ztf_acc} (Appendix~\ref{app:implementation}). We also ran the model- and data-randomisation sanity checks of Paper~I on the seed-42 deep models (20 test objects, Spearman correlation between trained and randomised attributions). The outcome is the same as on \plasticc. The CNN1D passes the model-randomisation test ($\rho_{\rm model} = 0.000$) and fails the data-randomisation test ($\rho_{\rm data} = 0.999$); the LSTM fails both ($\rho_{\rm model} = 0.999$, $\rho_{\rm data} = 1.000$); the CNN2D passes both ($\rho_{\rm model} = 0.000$, $\rho_{\rm data} = 0.301$). The time-series attributions are therefore input dominated on ZTF as they were on \plasticc, and the image attributions are not, which has a consequence for the collapse discussed in Sect.~\ref{sec:ztf_results}.

\subsection{Results}
\label{sec:ztf_results}

\begin{figure*}
\centering
\includegraphics[width=\textwidth]{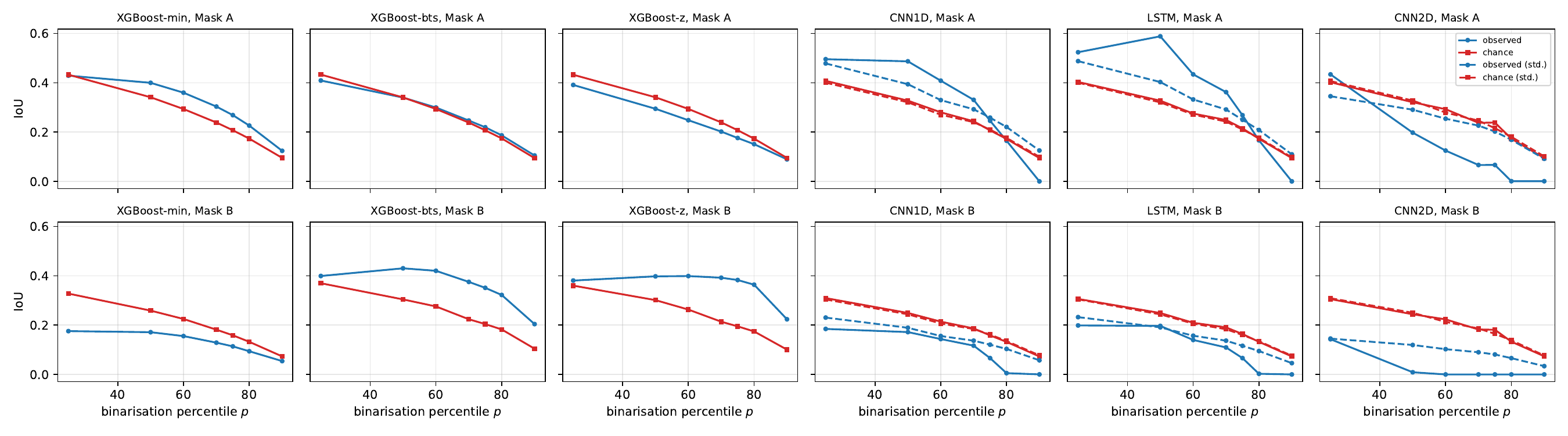}
\caption{As Fig.~\ref{fig:sweep}, for ZTF BTS (seed 42): observed plausibility and chance level against the binarisation percentile under Mask~A (top) and Mask~B (bottom). Dashed: deep models after per-slot standardisation.}
\label{fig:ztf_sweep}
\end{figure*}

Table~\ref{tab:ztf_calib} gives the calibrated scores at $p = 50$ under both masks, and Fig.~\ref{fig:ztf_sweep} the threshold sweeps. We take the four questions of Sect.~\ref{sec:results} in turn.

\begin{table}
\caption{Calibrated plausibility on ZTF BTS at $p = 50$, five seeds.}
\label{tab:ztf_calib}
\centering
\footnotesize
\setlength{\tabcolsep}{2.5pt}
\begin{tabular}{clccccc}
\toprule
 & Model & Obs. & Ch. & Ceil. & Resc. & Resc.$^S$ \\
\midrule
A & LSTM, raw    & 0.592 & 0.326 & 0.933 & $+0.44$ & $+0.39$ \\
A & CNN1D, raw   & 0.503 & 0.325 & 0.929 & $+0.30$ & $+0.23$ \\
A & LSTM, std.   & 0.405 & 0.321 & 0.911 & $+0.14$ & $+0.07$ \\
A & CNN1D, std.  & 0.384 & 0.320 & 0.909 & $+0.11$ & $+0.03$ \\
A & XGB-min      & 0.400 & 0.341 & 1.000 & $+0.09$ & $+0.09$ \\
A & XGB-bts      & 0.340 & 0.341 & 1.000 & $-0.00$ & $-0.00$ \\
A & CNN2D, std.  & 0.295 & 0.329 & 0.934 & $-0.06$ & $+0.02$ \\
A & XGB-z        & 0.295 & 0.341 & 1.000 & $-0.07$ & $-0.07$ \\
A & CNN2D, raw   & 0.199 & 0.322 & 0.915 & $-0.21$ & $-0.18$ \\
\midrule
B & XGB-bts      & 0.430 & 0.304 & 0.846 & $+0.23$ & $+0.23$ \\
B & XGB-z        & 0.398 & 0.301 & 0.786 & $+0.20$ & $+0.20$ \\
B & LSTM, std.   & 0.194 & 0.244 & 0.828 & $-0.08$ & $+0.05$ \\
B & LSTM, raw    & 0.194 & 0.248 & 0.848 & $-0.09$ & $+0.04$ \\
B & CNN1D, std.  & 0.186 & 0.244 & 0.826 & $-0.10$ & $+0.02$ \\
B & CNN1D, raw   & 0.169 & 0.247 & 0.845 & $-0.13$ & $-0.07$ \\
B & XGB-min      & 0.171 & 0.259 & 0.909 & $-0.14$ & $+0.00$ \\
B & CNN2D, std.  & 0.121 & 0.250 & 0.859 & $-0.21$ & $-0.01$ \\
B & CNN2D, raw   & 0.010 & 0.245 & 0.832 & $-0.40$ & $-0.78$ \\
\bottomrule
\end{tabular}
\tablefoot{First column: mask. Ch.: chance level; XGB: XGBoost. In-mask fractions run from 0.77 (LSTM raw, Mask~A) to 0.02 (CNN2D raw, Mask~B) and follow the rescaled score. Mask~A: $K/D = 10/20$, random in-mask fraction 0.50. Mask~B: $K/D = 11/26$ ($11/27$ for XGBoost-z), random in-mask fraction 0.42. Sorted by the rescaled score within each mask. Resc.$^S$: support-aware rescaled score. For the time-series models the support excludes the identically-zero median slot (18 of 20 slots under Mask~A), and for the CNN2D it is reduced by the slope slot (Sect.~\ref{sec:projection}), which is why Resc.$^S$ differs from Resc.\ for them even there. XGBoost-min and the three deep models have no entry in the six cross-band slots and can never select them under Mask~B (Sect.~\ref{sec:selsize}). The CNN2D slope slot is zero in 89\% of its band-samples under both masks (Sect.~\ref{sec:projection}), which reduces its support and is why its raw support-aware value under Mask~B is so negative. Bootstrap 95\% intervals over objects have half-widths of 0.01 for every row except the standardised time-series models under Mask~A (0.015).}
\end{table}

\paragraph{Chance and ceiling.} The chance level spans 0.244 to 0.341 across the model-mask combinations. This is a factor of 1.4 rather than the factor of two of \plasticc, because the selected-set sizes are closer (9 to 14 features against 10 to 30). Even so, the raw scores mislead in the same way. Under Mask~A the two time-series models, at a raw 0.592 (LSTM) and 0.503 (CNN1D) against 0.400 for XGBoost-min, appear far more plausible than the tree model. This is exactly the pattern that Paper~I reported for \plasticc. After per-slot standardisation their raw scores are 0.405 and 0.384, close to the tree model's 0.400, and their rescaled scores fall from $+0.44$ and $+0.30$ to $+0.14$ and $+0.11$, close to XGBoost-min at $+0.09$. On the reduced basis of Sect.~\ref{sec:fix} they are $+0.11$ and $+0.08$ against $+0.04$. The two-band replica reproduces the \plasticc result of Sect.~\ref{sec:fix} in full, and for two architectures.

\paragraph{Threshold sensitivity.} The chance-relative ordering again depends on $p$. Under Mask~A, XGBoost-bts is at chance at $p = 50$ (0.340 against 0.341) and above it at $p = 75$ and $p = 90$ (rescaled $-0.00$, $+0.04$, $+0.10$; 95\% intervals $[-0.01, +0.01]$, $[+0.03, +0.06]$, $[+0.06, +0.13]$). Under Mask~B, XGBoost-bts and XGBoost-z widen their margin over chance as $p$ increases (Fig.~\ref{fig:ztf_sweep}, bottom), because their top-ranked features are the cross-band ones. At $p = 90$ XGBoost-bts selects the colour at peak in 96\% of objects and the rise time in 90\%. A single threshold would, again, report different conclusions for different choices.

\paragraph{The collapse.} The projected attributions of the two time-series models collapse at $p = 90$ exactly as on \plasticc. Each selects the two kurtosis slots ($g$ and $r$) in 98--100\% of objects and reaches an $\iou$ of 0.000 under both masks, against a chance level of 0.07 to 0.09. The per-slot scales are the same as on \plasticc: the median kurtosis slot is 59 (CNN1D) and 67 (LSTM), the median mean slot $1.3 \times 10^{-3}$ and $2.8 \times 10^{-3}$. Standardisation restores a sample-dependent selection, with no feature selected in more than 33\% of objects, and a score above chance at $p = 90$ under Mask~A (0.125 against 0.100 for CNN1D, 0.110 against 0.098 for LSTM). The collapse is thus a property of the projection. It recurs on both surveys, for every passband count, architecture, and class taxonomy tested here. One qualification is due. For an attribution that is dominated by the input, as the sanity checks show the ZTF CNN1D and LSTM attributions to be, the kurtosis of the attribution profile is essentially the kurtosis of the light curve, which is peaked for any transient survey; that the kurtosis slot dominates on ZTF as on \plasticc is then expected, and for these two models the ZTF replica is a test of the projection on input-like profiles. The CNN2D, whose attributions pass both sanity checks, provides the test on independent attributions. It collapses in the same way: at $p = 90$ the raw image projection selects the two \texttt{n\_obs} slots in 99--100\% of objects and reaches an $\iou$ of 0.001 against a chance level of 0.096, because the \texttt{n\_obs} slot is exactly 1.00 for a dense image attribution, as on \plasticc; rank standardisation brings it to chance (0.092 against 0.102) with no feature selected in more than 26\% of objects. The collapse therefore does not depend on the attribution being input dominated.

\paragraph{Mask dependence.} The set of models above chance is not the same under the two masks. Under Mask~A it is XGBoost-min and the two time-series models; the CNN2D is at or below chance under both masks ($-0.06$ and $-0.21$ standardised), as it was on \plasticc. Under Mask~B it is XGBoost-bts and XGBoost-z, at $+0.23$ and $+0.20$, while XGBoost-min, CNN1D, and LSTM fall to $-0.14$, $-0.10$, and $-0.08$ (the deep models standardised). Part of this is structural, and the support-aware column measures exactly how much. The models with a per-band basis cannot select the cross-band features that make up five of Mask~B's eleven entries. Under the support-restricted null their Mask~B scores are $+0.00$ (XGBoost-min), $+0.02$ (CNN1D), $+0.05$ (LSTM), and $-0.01$ (CNN2D), the deep models standardised: within the features they have, they are at chance, not below it. The negative full-basis values are the price of the missing support, not a preference against the mask. The part that is not structural is informative. XGBoost-bts is at chance under Mask~A because it spends its attribution on the cross-band features that Mask~A does not contain, and it is well above chance under Mask~B because those features are what Mask~B rewards. A plausibility score is therefore a statement about a model \emph{and} a mask. The calibrated protocol makes the dependence visible, where the raw score would hide it inside numbers of different scale. Which mask is the right one is a domain question, not a metric one. The BTS literature favours Mask~B, and under Mask~B the models that use the BTS features are the plausible ones, which is at least self-consistent.

\paragraph{The redshift-aware model.} XGBoost-z is the best classifier by a wide margin (balanced accuracy 0.68 against 0.53 for XGBoost-bts, Table~\ref{tab:ztf_acc}). Under Mask~B it is slightly less plausible than XGBoost-bts ($+0.20$ against $+0.23$), with the absolute magnitude taking part of the attribution mass that the flux-only model spends on colour and rise time. Accuracy and plausibility are, as in Paper~I, distinct axes.

% =====================================================================
\section{Discussion}
\label{sec:discussion}

\paragraph{Generality.} Nothing in Sects.~\ref{sec:metric} to \ref{sec:protocol} uses the astrophysical content of the features or the mask. The chance and ceiling of Eqs.~(\ref{eq:ceil}) and (\ref{eq:chance}) depend on $|A_p|$, $K$, and $D$ only. The threshold dependence arises whenever models differ in how their attribution mass is distributed across the mask boundary. The collapse arises whenever a projection fills the basis with mixed-scale statistics. Metrics of this family that binarise an attribution at a per-sample percentile and compare it with a ground-truth set, as several of the Quantus localisation metrics do \citep{hedstrom2023}, are subject to rule 2 of Sect.~\ref{sec:protocol}. Threshold-free variants such as relevance mass \citep{arras2022}, single-point variants such as the pointing game \citep{zhang2018}, and fixed-$k$ variants such as relevance rank accuracy trade this dependence for the ones discussed in Appendix~\ref{app:binarisations}.  The projection effect is specific to cross-representation set-ups, but those are the norm whenever the mask is defined on features that some models do not consume.

The concern is of the same family as other critiques of \xai evaluation axes. Deletion and insertion curves \citep{petsiuk2018} and the ROAR retraining protocol of \citet{hooker2019} are sensitive to the out-of-distribution inputs that perturbation creates, and the latter was proposed in part to control that dependence. In each case a quantity that the metric treats as fixed turns out to depend on the model or on the data. The plausibility case is the same pattern applied to the selected-set size, and the same remedy applies: identify the dependence, and report the metric relative to it. The binarisation itself is a second, independent source of the same kind of dependence, and our threshold sweep and the mean rescaled score over $p$ (Sect.~\ref{sec:uncertainty}) are the corresponding controls for a per-sample percentile threshold. Attribution variability across explainers is a third source, and Appendix~\ref{app:explainers} shows how far the plausibility conclusions of this paper carry across three gradient-based explainers.

\paragraph{What the fix does not repair.} Standardisation makes the slots commensurable. It does not make the projection faithful. The projected models remain near chance after rank standardisation, which is consistent with two readings. Either integrated gradients on raw light curves do not concentrate on the mask proxies, or the hand-designed projection does not carry the information that would show that they do. Paper~I found that the LSTM and CNN1D attributions fail the model- and data-randomisation sanity checks of \citet{adebayo2018}, which favours the first reading for those two models. The question is open for CNN2D and ViT, which pass the checks. The null-referenced scale of Appendix~\ref{app:nullref} places them above chance when the magnitude slots are normalised by the sample mean and below it when they are normalised by the maximum, so it does not decide between the two readings; a learned alignment, or a null built from label-permuted retraining, would. Such an alignment is the natural extension. We have not attempted one here, for a reason worth stating. A learned map from the native attribution to the mask basis needs a training target. The mask itself cannot be the target, since a projection trained to hit the mask would make any model look plausible. The tabular attribution of a paired native-basis model can be a target, but the projection then measures agreement with the paired model rather than with the expert. The FIX benchmark \citep{jin2025} avoids a projection by scoring alignment with expert-defined feature groups, at the cost of requiring expert features in each native space. Defining a target that is neither circular nor a proxy for another model is the open problem, and it is a separate paper.

\paragraph{The mask.} As in Paper~I the mask is a literature consensus, not a physical ground truth, and a different expert would draw a different one. The results here are insensitive to that choice in a specific sense. Chance and ceiling depend on $K$ only, and the collapse selects the same slots whatever the mask; the score it produces, like the threshold dependence, depends on which slots the mask contains. What a different mask would change is which models come out above chance. That is exactly the question the calibrated metric is designed to answer reliably.

\paragraph{Limitations.} All \plasticc results are for one dataset, with TreeSHAP for the tree-based models and gradient-based explainers for the deep models; Sect.~\ref{sec:fix} shows the projected results for three gradient explainers, but not for perturbation-based ones such as KernelSHAP or occlusion, which Paper~I identified as the natural alternative for the two recurrent and convolutional models whose gradient attributions fail the sanity checks. The ZTF instantiation uses three deep models, all weak classifiers (the two time-series models with input-dominated attributions by the sanity checks, the image model not), and a class taxonomy whose two smallest classes have 19 and 8 test objects. The plausibility results are conditional on the learned functions and do not depend on the models being competitive. A stronger deep model on a time-gridded representation would nevertheless be a better test of whether the projected attributions carry the mask proxies at all. Finally, the mask of Paper~I and the two masks used here are the only three we have examined; the mask dependence of Sect.~\ref{sec:ztf} shows that the conclusion \emph{which models are plausible} should always be read as conditional on the mask, and our protocol makes that conditioning explicit rather than removing it. Mask~B was drawn by the author from the BTS literature and, like the mask of Paper~I, has not been validated by an independent expert.

% =====================================================================
\section{Conclusions}
\label{sec:conclusions}

The expert-mask $\iou$, used as a plausibility score for machine-learning explanations, is not comparable across models when the binarisation threshold is a per-sample percentile. The size of the selected set follows the sparsity of the attribution and carries the chance level and ceiling with it. On the nine \plasticc classifiers of Paper~I, computed from the cached attributions of Paper~I with two controls on new attributions:
\begin{enumerate}
\item the chance level and ceiling follow in closed form from the selected-set size, and the chance level spans a factor of two across models; the correction introduced in Paper~I, which separates the raw tie between Avocado and a CNN1D into rescaled scores a factor of 2.4 apart, is thereby made exact and extended to models of partial support through a support-aware score;
\item the chance-relative verdict on a model can change with the binarisation threshold, a property of the metric that we document on native-basis models on both surveys; on \plasticc the change of ordering between families is driven by the projection effect below;
\item at stringent thresholds every model whose attribution is projected into the mask basis collapses to the same six features in every sample, because the projection's statistical slots differ by four orders of magnitude in scale, and this holds for three gradient-based explainers;
\item a per-slot rank standardisation removes the collapse and, on \plasticc, the ordering change between families. It also shows that the margin of the time-series models at the standard threshold depends on the slot scales: after standardisation they remain above the tree-based models, by a smaller amount, and all four projected models lie within 0.10 of chance. The standardisation discounts any preference that is constant across samples, so this value is conservative.
\end{enumerate}
We propose a four-rule protocol: report $|A_p|$; report chance and ceiling and compare rescaled scores; sweep the threshold; standardise projected slots. We validate it on the two-band ZTF Bright Transient Survey, where the two metric properties and the projection effect recur: a raw advantage of the two time-series models over XGBoost (0.59 and 0.50 against 0.40) that standardisation reduces to close to the level of the tree model, a threshold-dependent verdict on a native-basis model, and the same collapse at $p = 90$ for all three deep models (kurtosis slots for the time-series models, \texttt{n\_obs} slots for the CNN2D, whose attributions pass the sanity checks). The calibrated scores there also show that the set of models above chance depends on which of two defensible expert masks is used, a dependence the raw score conceals. The rules apply to any expert-mask $\iou$ metric and cost seconds to follow.

\begin{acknowledgements}
This work made use of the PLAsTiCC dataset \citep{kessler2019} and of the ZTF Bright Transient Survey \citep{fremling2020, perley2020}. AP acknowledges support from INAF and from ICSC -- Centro Nazionale di Ricerca in HPC, Big Data e Quantum Computing, funded by the European Union -- NextGenerationEU. AP is also supported by INFN, Sezione di Catania. This research made use of Python packages including PyTorch, scikit-learn, XGBoost, captum, and matplotlib. The \plasticc analysis in this paper was carried out on the cached outputs of the \texttt{astro-xai-bench} benchmark and required no new model training; the controls of Appendices~\ref{app:explainers} and~\ref{app:nullref} (Tables~\ref{tab:altexp} and~\ref{tab:nullref}) required new attributions of the trained and of untrained networks, but no training.
Based on observations obtained with the Samuel Oschin Telescope 48-inch and the 60-inch Telescope at the Palomar Observatory as part of the Zwicky Transient Facility project. ZTF is supported by the National Science Foundation under Grants No. AST-1440341 and AST-2034437 and a collaboration including current partners Caltech, IPAC, the Weizmann Institute of Science, the Oskar Klein Center at Stockholm University, the University of Maryland, Deutsches Elektronen-Synchrotron and Humboldt University, the TANGO Consortium of Taiwan, the University of Wisconsin at Milwaukee, Trinity College Dublin, Lawrence Livermore National Laboratories, IN2P3, University of Warwick, Ruhr University Bochum, Northwestern University and former partners the University of Washington, Los Alamos National Laboratories, and Lawrence Berkeley National Laboratories. Operations are conducted by COO, IPAC, and UW. This work has made use of data and services provided by the ALeRCE broker \citep{forster2021}.
The text of this manuscript was drafted with the assistance of Claude (Anthropic), which also assisted in writing the analysis scripts. The author designed the study, verified all results, and is responsible for the content.
\end{acknowledgements}

\section*{Data availability}
The \texttt{astro-xai-bench} benchmark code of Paper~I is public at \url{https://github.com/antopag/astro-xai-bench}, and the scripts that implement the calibration protocol and produce the tables and figures of this paper are part of the same repository. The scripts for the controls of Sect.~\ref{sec:fix} and the appendices (other explainers, the reference scale from untrained networks, and the reduced-basis check) and for the ZTF sanity checks, the CNN2D, and the selection of the deep-model configuration on the validation set (\texttt{scripts/ztf\_cnn1d\_grid.py}) of Sect.~\ref{sec:ztf} will be added upon acceptance, and the repository will be archived as a new version on Zenodo (concept DOI: 10.5281/zenodo.21901214, which will resolve to that version). The same Zenodo release will include the cached per-sample attributions on which the analysis depends: for seed 42, the 50-object sets of the deep and physics-informed models and the full test set of the tree-based models, and the list of ZTF object identifiers. The PLAsTiCC training set and the ZTF Bright Transient Survey catalogue are public, and the ZTF photometry was retrieved through the ALeRCE broker.

\bibliographystyle{aa}
\bibliography{references}

\begin{appendix}

\section{Robustness of the standardisation: explainers and harmonisations}
\label{app:explainers}

\paragraph{Explainers.} The projected results of Sect.~\ref{sec:fix} are for integrated gradients. Table~\ref{tab:altexp} repeats the calibration for the same four models and the same 50 objects (seed 42) with two other gradient-based explainers: GradientSHAP \citep{lundberg2017, erion2021}, an expectation of $(x - x') \cdot \nabla F$ over a distribution of baselines, and SmoothGrad \citep{smilkov2017} applied to integrated gradients, that is, integrated gradients averaged over Gaussian perturbations of the input. Three things are stable across the three explainers. The $p = 90$ collapse occurs for every model and every explainer on the raw projection ($\iou$ of 0.000 to 0.002 in all twelve cases), which confirms that it belongs to the projection and not to the attribution method. Rank standardisation removes it in all twelve cases. And the two image models are at chance at $p = 50$ and $p = 75$ after standardisation whatever the explainer. One thing is not stable: the raw $p = 50$ advantage of the two time-series models is specific to integrated gradients. With GradientSHAP and SmoothGrad the raw LSTM score is at or below chance ($-0.08$, $-0.05$) and the raw CNN1D score is within 0.08 of it, and after standardisation all three explainers agree on a small positive value ($+0.03$ to $+0.09$). The reading of Sect.~\ref{sec:fix}, that the size of the raw time-series advantage depends on the scale of the projected slots, is therefore reinforced: the only explainer that produces the raw advantage is the one whose attribution profiles are peaked enough to inflate the kurtosis slot. DeepSHAP was not run, since the DeepLift implementation of Captum \citep{kokhlikyan2020} supports neither the cuDNN LSTM nor the attention and normalisation layers of the ViT.

\begin{table}
\caption{Rescaled plausibility of the projected models under three gradient-based explainers, seed 42, 50 objects.}
\label{tab:altexp}
\centering
\small
\setlength{\tabcolsep}{3pt}
\begin{tabular}{llcccccc}
\toprule
 & & \multicolumn{3}{c}{Raw projection} & \multicolumn{3}{c}{Rank standardised} \\
\cmidrule(lr){3-5}\cmidrule(lr){6-8}
Model & Explainer & $p50$ & $p75$ & $p90$ & $p50$ & $p75$ & $p90$ \\
\midrule
LSTM  & IG     & $+0.24$ & $-0.02$ & $-0.43$ & $+0.08$ & $+0.10$ & $+0.06$ \\
      & GS     & $-0.08$ & $-0.18$ & $-0.43$ & $+0.04$ & $+0.05$ & $+0.07$ \\
      & SG     & $-0.05$ & $-0.17$ & $-0.43$ & $+0.03$ & $+0.04$ & $-0.03$ \\
CNN1D & IG     & $+0.28$ & $-0.01$ & $-0.43$ & $+0.09$ & $+0.12$ & $+0.18$ \\
      & GS     & $+0.05$ & $-0.13$ & $-0.42$ & $+0.03$ & $+0.06$ & $+0.04$ \\
      & SG     & $+0.08$ & $-0.07$ & $-0.43$ & $+0.05$ & $+0.07$ & $+0.11$ \\
CNN2D & IG     & $-0.22$ & $-0.28$ & $-0.43$ & $-0.01$ & $+0.01$ & $-0.08$ \\
      & GS     & $-0.20$ & $-0.27$ & $-0.43$ & $-0.03$ & $-0.03$ & $-0.12$ \\
      & SG     & $-0.22$ & $-0.29$ & $-0.43$ & $+0.00$ & $+0.02$ & $-0.04$ \\
ViT   & IG     & $-0.02$ & $-0.12$ & $-0.43$ & $+0.02$ & $-0.04$ & $-0.11$ \\
      & GS     & $-0.15$ & $-0.23$ & $-0.43$ & $-0.01$ & $-0.03$ & $-0.07$ \\
      & SG     & $-0.03$ & $-0.13$ & $-0.43$ & $+0.03$ & $-0.02$ & $-0.12$ \\
\bottomrule
\end{tabular}
\tablefoot{IG: integrated gradients (50 steps, zero baseline), rows from the cached attributions of Paper~I; GS: GradientSHAP (25 samples, 20 training inputs as baselines); SG: SmoothGrad over integrated gradients (16 noise samples, $\sigma = 0.15$), both recomputed on the same checkpoints and objects. A value of $-0.43$ at $p = 90$ is the rescaled score of an $\iou$ of zero. The IG rows differ from Tables~\ref{tab:calibration} and~\ref{tab:standardised} by being one seed rather than five.}
\end{table}

\paragraph{Harmonisations.} Defining the ranks on a random half of the test objects and applying them to the other half changes the rescaled scores by at most 0.06 (Table~\ref{tab:harmonise}, column Rank$_{\rm ref}$). Rank standardisation is one of several ways to harmonise scale. Table~\ref{tab:harmonise} compares it with a per-slot $z$-score, a robust (median and median absolute deviation) scaling, and a quantile-to-normal map. The quantile map is monotone in the rank and gives identical selections. The $z$-score and robust scalings differ in the tails and move individual scores by up to 0.22 at $p = 50$ (ViT, $z$-score). All four remove the $p = 90$ collapse for LSTM and CNN1D. For the two image models the rank and quantile maps bring the $p = 90$ score to within 0.07 of chance, whereas the $z$-score and robust scalings leave it at $-0.35$ to $-0.38$: both map the constant \texttt{n\_obs} slot to a single value at the top of the sample, and so keep part of the collapse. We keep the rank because it has no free parameter, no dependence on the tail shape, and a defined behaviour for constant slots.

\begin{table}
\caption{Rescaled plausibility of the projected models under alternative per-slot harmonisations, five seeds, at $p = 50$ and $p = 90$.}
\label{tab:harmonise}
\centering
\small
\setlength{\tabcolsep}{3pt}
\begin{tabular}{lcccccc}
\toprule
Model & Raw & Rank & Rank$_{\rm ref}$ & $z$-score & Robust & Quantile \\
\midrule
\multicolumn{7}{l}{\emph{$p = 50$}} \\
LSTM  & $+0.25$ & $+0.10$ & $+0.07$ & $-0.01$ & $+0.08$ & $+0.10$ \\
CNN1D & $+0.28$ & $+0.09$ & $+0.05$ & $+0.09$ & $+0.18$ & $+0.09$ \\
CNN2D & $-0.22$ & $-0.01$ & $-0.02$ & $-0.10$ & $-0.11$ & $-0.02$ \\
ViT   & $-0.01$ & $+0.03$ & $-0.02$ & $-0.19$ & $-0.13$ & $+0.03$ \\
\midrule
\multicolumn{7}{l}{\emph{$p = 90$}} \\
LSTM  & $-0.43$ & $+0.07$ & $+0.01$ & $+0.01$ & $+0.05$ & $+0.07$ \\
CNN1D & $-0.43$ & $+0.16$ & $+0.10$ & $+0.13$ & $+0.21$ & $+0.16$ \\
CNN2D & $-0.43$ & $-0.07$ & $-0.06$ & $-0.38$ & $-0.36$ & $-0.07$ \\
ViT   & $-0.43$ & $-0.07$ & $-0.10$ & $-0.38$ & $-0.34$ & $-0.07$ \\
\bottomrule
\end{tabular}
\tablefoot{Rank$_{\rm ref}$: ranks defined on a random half of the test objects and applied to the other half. At $p = 90$ the raw value $-0.43$ is the rescaled score of an $\iou$ of zero. The $z$-score and robust columns keep the constant \texttt{n\_obs} slot of the image models at the top of every sample (see text).}
\end{table}
\FloatBarrier

\section{A reference scale from untrained networks}
\label{app:nullref}

A reference scale that comes from outside the model's own distribution is meant to separate preferences that are constant across samples from differences of scale, and we report one such scale as a third estimate. For each projected model we built five copies of the same architecture with random weights, attributed them with integrated gradients on the same 50 objects, and projected them with the same map: the median of each slot over these uninformed models is the scale a statistic takes when the attribution carries no information about the data. The real projections, divided slot by slot by this scale, are commensurable without any reference to the model's own sample distribution, so a preference that is constant across samples survives. One normalisation is required first: a trained model produces attributions of a global magnitude three orders larger than an untrained one, so the five magnitude slots (mean, standard deviation, range, median, maximum) are divided by each sample's own mean attribution before the ratio is taken, which leaves the shape slots (fraction active, skewness, kurtosis, slope, fraction above mean) untouched. The choice of this normalisation matters for the image models. Without it the global magnitude, about three orders larger for a trained network than for an untrained one, places the magnitude slots at the top of every sample; three of them are mask features, and the resulting scores ($+0.39$ to $+0.44$ for all four models) reflect that construction rather than the attributions. The two normalisations that remain ask different questions. Dividing by the sample's maximum over the six bands compares each band's peak with that of the strongest band. The untrained image networks spread their peaks evenly across bands, so that this ratio clusters near one, whereas the trained ones concentrate them; the range and maximum slots, both mask features, then fall below their untrained values and leave the selection, and the scores are $-0.14$ (CNN2D) and $-0.06$ (ViT). Dividing by the sample's mean compares each band's peak with the sample's average attribution, a peak-to-mean ratio that is larger for the trained image networks than for the untrained ones, and the scores are $+0.29$ and $+0.48$. Both questions are defensible. For the time-series models the two normalisations agree to within 0.06; for the image models the sign of the null-referenced estimate depends on which question is asked, and Table~\ref{tab:nullref} reports both. Under the mean normalisation the collapse does not occur: at $p = 90$ no feature is selected in more than 80\% of objects and every model is above chance. At $p = 50$ the mean-normalised scores lie between the raw and the rank-standardised ones for the time-series models ($+0.18$ for LSTM, $+0.09$ for CNN1D) and above both for the image models ($+0.29$ for CNN2D, $+0.48$ for ViT). Under this normalisation the ordering differs from the raw one and tracks the sanity checks of Paper~I: the two models whose attributions pass them (CNN2D, ViT) are the ones whose projected range and maximum, as peak-to-mean ratios, exceed those of an untrained network by factors of 1.7 to 8.5, whereas for the input-dominated CNN1D every slot is within 10\% of its untrained value, and the null reference accordingly finds little to reward. This is consistent with the caution of Paper~I (its Sect.~6.4) that the low raw plausibility of the Gramian-angular-field models reflects the projection rather than a lack of physical information in that representation, a caution that the slope-slot mechanism of Sect.~\ref{sec:projection} supports independently of any normalisation. This estimate is from one seed and five random draws and is offered as a check rather than as a replacement for the rank, and, for the image models, depends on the normalisation discussed above; a null built from label-permuted retraining, as in the data-randomisation test, would be the natural next step.

\begin{table}
\caption{Rescaled plausibility of the projected models under the null-referenced slot scaling, seed 42, 50 objects.}
\label{tab:nullref}
\centering
\small
\setlength{\tabcolsep}{3.5pt}
\begin{tabular}{lcccccc}
\toprule
 & \multicolumn{3}{c}{Null-ref.\ (mean)} & \multicolumn{3}{c}{Null-ref.\ (max)} \\
\cmidrule(lr){2-4}\cmidrule(lr){5-7}
Model & $p50$ & $p75$ & $p90$ & $p50$ & $p75$ & $p90$ \\
\midrule
LSTM  & $+0.18$ & $+0.16$ & $+0.20$ & $+0.12$ & $+0.12$ & $+0.14$ \\
CNN1D & $+0.09$ & $+0.05$ & $+0.01$ & $+0.08$ & $+0.02$ & $-0.03$ \\
CNN2D & $+0.29$ & $+0.31$ & $+0.39$ & $-0.14$ & $-0.00$ & $-0.02$ \\
ViT   & $+0.48$ & $+0.46$ & $+0.55$ & $-0.06$ & $-0.05$ & $-0.11$ \\
\bottomrule
\end{tabular}
\tablefoot{Each slot divided by its median over five random-weight copies of the same architecture, after normalising the five magnitude slots by each sample's mean attribution (mean) or by its maximum (max); integrated gradients throughout. The variant without normalisation is excluded because it is dominated by the global magnitude (see text). The raw and rank-standardised values for the same objects are the IG rows of Table~\ref{tab:altexp}.}
\end{table}
\FloatBarrier

\section{Data and implementation details}
\label{app:implementation}

\paragraph{ZTF data.} The BTS catalogue was downloaded on 2026-09-09 from the BTS explorer (\url{https://sites.astro.caltech.edu/ztf/bts/explorer.php}) with the explorer's quality cut enabled (\texttt{quality=y}), which yielded 7\,180 transients with a spectroscopic type and redshift.
The BTS quality cut keeps objects with light-curve coverage before, around, and after peak, peaking after 2018 May 1, passing the most recent version of the alert filter, with reference frames uncontaminated by transient light, still visible at night (elevation above 30 degrees) one month after peak, and in fields with Galactic extinction $A_V < 1$ mag.
Detections were queried on 2026-09-09 from the ALeRCE REST API (\texttt{api.alerce.online/ztf/v1/objects/<oid>/detections}) with plain HTTP requests, without the ALeRCE Python client; only alert (difference-image) detections with \texttt{isdiffpos} equal to 1 were kept, so that no forced photometry and no negative-difference detections enter the light curves. Magnitudes were converted to flux with a zero-point of 27.5 and no extinction correction was applied; the quality cut restricts the sample to $A_V < 1$ mag. The absolute $r$ magnitude at peak of the redshift-aware model uses a flat $\Lambda$CDM cosmology with $H_0 = 70$ km s$^{-1}$ Mpc$^{-1}$ and $\Omega_{\rm m} = 0.3$, the BTS spectroscopic redshift, no K-correction, and no extinction correction. The six cross-band features are computed from the raw fluxes before normalisation: the $r$ peak is the brightest $r$ detection; the colour at peak is the $g$ magnitude at the $g$ epoch nearest to the $r$ peak minus the $r$ peak magnitude; the colour slope is the linear-fit slope of $g - r$ against time over the $g$ epochs, with the $r$ flux linearly interpolated at those epochs; the rise time is the interval from the first $r$ detection to the $r$ peak and the fade time from the peak to the last $r$ detection; the half-peak width is the number of $r$ epochs with flux at or above half the peak flux multiplied by the mean $r$ cadence. GASF images use 224 pixels per side: light curves with more than 224 epochs are reduced by piecewise aggregate approximation, those with fewer are linearly interpolated to 224 points, and each band is rescaled to $[-1, 1]$ before the angular transform. The ZTF train/validation/test split is stratified with seed 42 and is the same for all runs; the five training seeds (42, 123, 456, 789, and 1024) set the PyTorch, NumPy, and Python random states and therefore vary the weight initialisation, the dropout masks, and the mini-batch order of the deep models, and are passed as \texttt{random\_state} to XGBoost, which is deterministic here because no subsampling is used. The CNN1D training configuration (square-root-balanced class weights, learning rate $3 \times 10^{-4}$, no weight decay, dropout 0.5, best-validation-loss restore) was selected among 16 candidates by balanced accuracy on the validation set (seed 42); the LSTM and the CNN2D use the same recipe. The candidates were the combinations of class weights (square-root balanced or none), learning rate ($10^{-3}$, $3 \times 10^{-4}$), weight decay (0, $10^{-3}$), and dropout (0.3, 0.5); the LSTM and the CNN2D keep their architectural dropout of 0.3. One CNN1D seed (456) converged to the majority class (balanced accuracy 0.20); it is kept in all averages, and excluding it changes the CNN1D scores quoted in Sect.~\ref{sec:ztf_results} by at most 0.09.

\begin{table}
\caption{ZTF BTS sample after selection.}
\label{tab:ztf_data}
\centering
\small
\setlength{\tabcolsep}{3.5pt}
\begin{tabular}{lrrrrrr}
\toprule
Split & Total & Ia & II & Ib/c & SLSN & TDE \\
\midrule
Train & 4\,606 & 3\,423 & 770 & 319 & 68 & 26 \\
Val.  & 658   & 489   & 110 & 46  & 9  & 4  \\
Test  & 1\,317 & 979   & 220 & 91  & 19 & 8  \\
\bottomrule
\end{tabular}
\tablefoot{Columns Ia, II, Ib/c are the SN classes. Ib/c: stripped-envelope SNe, including IIb (Sect.~\ref{sec:ztf_data}). SN~Ia are 74\% of the sample; the majority-class accuracy on the test set is 0.743.}
\end{table}

\begin{table}
\caption{Test-set classification on ZTF BTS, mean over five seeds.}
\label{tab:ztf_acc}
\centering
\small
\setlength{\tabcolsep}{3.5pt}
\begin{tabular}{lccc}
\toprule
Model & Acc. & Bal.\ acc. & $F_1$ (macro) \\
\midrule
XGBoost-min & 0.793 & 0.330 & 0.342 \\
XGBoost-bts & 0.860 & 0.532 & 0.557 \\
XGBoost-z   & 0.896 & 0.681 & 0.672 \\
CNN1D       & $0.756 \pm 0.009$ & $0.247 \pm 0.040$ & $0.243 \pm 0.053$ \\
LSTM        & $0.788 \pm 0.006$ & $0.375 \pm 0.007$ & $0.377 \pm 0.015$ \\
CNN2D       & $0.764 \pm 0.007$ & $0.316 \pm 0.006$ & $0.311 \pm 0.011$ \\
\bottomrule
\end{tabular}
\tablefoot{Majority-class accuracy 0.743, chance balanced accuracy 0.20. The three deep models are weak classifiers on these representations, as their \plasticc counterparts were. One CNN1D seed converges to the majority class (Appendix~\ref{app:implementation}). The plausibility analysis is conditional on each model's learned function and does not require the models to be competitive.}
\end{table}

\paragraph{Implementation.} The percentile of Eq.~(\ref{eq:select}) is computed with linear interpolation between order statistics (\texttt{numpy.percentile}, default). Skewness and kurtosis of the attribution profiles are the Fisher definitions with biased estimators (\texttt{scipy.stats.skew} and \texttt{kurtosis}, defaults), the latter being the excess kurtosis. Integrated gradients are computed with 50 integration steps (Captum's default Gauss--Legendre quadrature), zero baseline, and an internal batch size of 16; the model-randomisation and data-randomisation sanity checks use 30 steps. Bootstrap intervals are percentile intervals (2.5th and 97.5th percentiles) over 1\,000 resamples of the test objects. Ranks are mid-ranks: the average of the left and right insertion positions in the sorted positive values of the slot, divided by their number. The untrained copies of each architecture are instantiated with the default PyTorch initialisation of each module under \texttt{torch.manual\_seed(1000 + s)}, $s = 0, \dots, 4$; the ViT copy is the \texttt{timm} \texttt{vit\_small\_patch16\_224} architecture with random weights (\texttt{pretrained=False}), not an ImageNet backbone. Package versions: PyTorch 2.7.1, scikit-learn 1.8.0, XGBoost 3.2.0, Captum 0.8.0, NumPy 1.26.4, SciPy 1.17.1, matplotlib 3.10.8; SHAP is not used by the scripts of this paper, the TreeSHAP values of the ZTF models being computed with XGBoost's native \texttt{pred\_contribs}.
\FloatBarrier

\section{Threshold cuts}
\label{app:cuts}

Tables~\ref{tab:sweep} and~\ref{tab:sweep_std} list the observed and chance plausibility of the \plasticc models at three thresholds, before and after the per-slot standardisation of Sect.~\ref{sec:fix}; Fig.~\ref{fig:sweep} shows the full sweep.

\begin{table}
\caption{Observed / chance plausibility at three thresholds, seed 42.}
\label{tab:sweep}
\centering
\footnotesize
\setlength{\tabcolsep}{2.5pt}
\begin{tabular}{lcccccc}
\toprule
 & \multicolumn{2}{c}{$p = 50$} & \multicolumn{2}{c}{$p = 75$} & \multicolumn{2}{c}{$p = 90$} \\
\cmidrule(lr){2-3}\cmidrule(lr){4-5}\cmidrule(lr){6-7}
Model & Obs. & Ch. & Obs. & Ch. & Obs. & Ch. \\
\midrule
RF      & 0.229 & 0.262 & 0.134 & 0.174 & 0.059 & 0.087 \\
XGBoost & 0.224 & 0.262 & \textbf{0.189} & 0.173 & \textbf{0.102} & 0.087 \\
LSTM    & \textbf{0.375} & 0.249 & 0.156 & 0.163 & 0.000 & 0.087 \\
CNN1D   & \textbf{0.397} & 0.249 & 0.161 & 0.170 & 0.001 & 0.085 \\
CNN2D   & 0.150 & 0.254 & 0.022 & 0.172 & 0.000 & 0.085 \\
ViT     & 0.255 & 0.264 & 0.110 & 0.170 & 0.001 & 0.084 \\
Avocado & \textbf{0.412} & 0.140 & \textbf{0.232} & 0.087 & \textbf{0.119} & 0.048 \\
ParSNIP & \textbf{0.210} & 0.135 & \textbf{0.132} & 0.084 & \textbf{0.057} & 0.053 \\
\bottomrule
\end{tabular}
\tablefoot{Obs.: observed; Ch.: chance level. Bold: observed above chance. RF: Random Forest. Raw (unstandardised) projection. Values at $p = 50$ differ slightly from Table~\ref{tab:calibration} because they are for one seed.}
\end{table}

\begin{table}
\caption{As Table~\ref{tab:sweep}, after per-slot standardisation, projected models only.}
\label{tab:sweep_std}
\centering
\footnotesize
\setlength{\tabcolsep}{2.5pt}
\begin{tabular}{lcccccc}
\toprule
 & \multicolumn{2}{c}{$p = 50$} & \multicolumn{2}{c}{$p = 75$} & \multicolumn{2}{c}{$p = 90$} \\
\cmidrule(lr){2-3}\cmidrule(lr){4-5}\cmidrule(lr){6-7}
Model & Obs. & Ch. & Obs. & Ch. & Obs. & Ch. \\
\midrule
LSTM  & \textbf{0.291} & 0.249 & \textbf{0.222} & 0.166 & \textbf{0.102} & 0.090 \\
CNN1D & \textbf{0.298} & 0.250 & \textbf{0.229} & 0.164 & \textbf{0.126} & 0.087 \\
CNN2D & 0.254 & 0.257 & \textbf{0.180} & 0.174 & 0.073 & 0.089 \\
ViT   & \textbf{0.273} & 0.265 & 0.154 & 0.178 & 0.067 & 0.090 \\
\bottomrule
\end{tabular}
\end{table}
\FloatBarrier

\section{Other binarisation rules}
\label{app:binarisations}

The per-sample percentile is not the only way to binarise an attribution, and one may ask whether a different rule makes the calibration unnecessary. We compared two alternatives at seed 42 (rank-standardised projections). A \emph{fixed} $k = K = 21$ makes $|A_p|$, and hence chance and ceiling, identical for every model, and it is therefore comparable without calibration. It does so by forcing every model to the same sparsity. For the dense models the change is small (XGBoost $-0.09 \to -0.01$, CNN1D $+0.09 \to +0.07$, ViT $+0.02 \to -0.02$). For the sparse models it is not: Avocado has 21 non-zero slots and ParSNIP 16, so a fixed $k = 21$ selects their entire support, and their scores ($+0.43$ and $+0.24$) no longer measure a selection at all. A \emph{global} percentile, computed over the pooled attribution values of the whole test set, gives $|A_p|$ that varies across samples within a model as well as across models. It reproduces the per-sample results for the time-series and tree models to within 0.04, shifts the sparse models by up to 0.06, and moves the two image models by about 0.1, because their pooled distribution is dominated by the constant slot. Neither alternative removes the dependence of chance and ceiling on the sparsity of the support; the fixed $k$ hides it by removing the sparsity. The calibration is needed whenever models of different support are compared, whichever binarisation is used.
\FloatBarrier

\section{Sparsity dependence of the complexity metric}
\label{app:complexity}

Paper~I observed that the raw complexity $C_{\rm raw}$, the entropy of $|a|$ normalised by $\log N_{\rm eff}$ with $N_{\rm eff}$ the number of features above 5\% of the maximum, is biased by input dimensionality, and recommended the band-aggregated $C_{\rm band}$ for cross-representation comparison; its Gini-index check agreed with $C_{\rm band}$. Here we quantify the dependence of the normalisation on sparsity, which is the same pattern as the plausibility case: a quantity that follows the sparsity of the attribution is used as a fixed scale. Table~\ref{tab:complexity} evaluates the nine \plasticc models on the 60-feature basis, which is not the native basis of the projected models and therefore gives values that differ from $C_{\rm raw}$ of Paper~I, under the normalisation of Paper~I and two alternatives: the entropy normalised by $\log D$ with $D = 60$ fixed, and the Gini index of the attribution vector, which \citet{hurley2009} show to satisfy the sparsity axioms that the normalised entropy does not. Both keep the zero entries and are therefore invariant to $N_{\rm eff}$.

\begin{table}
\caption{Attribution complexity of the \plasticc models under three normalisations, five seeds.}
\label{tab:complexity}
\centering
\small
\setlength{\tabcolsep}{3.5pt}
\begin{tabular}{lcccc}
\toprule
Model & $S$ & $H/\log N_{\rm eff}$ & $H/\log D$ & Gini \\
\midrule
Random Forest & 60 & 0.926 & 0.864 & 0.553 \\
XGBoost       & 60 & 0.944 & 0.927 & 0.408 \\
LSTM          & 54 & 0.840 & 0.502 & 0.897 \\
CNN1D         & 54 & 0.849 & 0.504 & 0.896 \\
CNN2D         & 57 & 0.885 & 0.651 & 0.813 \\
ViT           & 60 & 0.880 & 0.782 & 0.683 \\
Avocado       & 21 & 0.922 & 0.683 & 0.781 \\
ParSNIP       & 16 & 0.914 & 0.619 & 0.815 \\
\bottomrule
\end{tabular}
\tablefoot{All three measures are evaluated on the 60-feature basis (the projected basis for the deep models), so the first column is the normalisation of Paper~I but not its $C_{\rm raw}$ values, which are computed on each model's native representation. $S$: mean number of non-zero slots per sample, rounded. $H/\log N_{\rm eff}$: entropy normalised by the log of the number of slots above 5\% of the maximum, as in Paper~I (lower is simpler); $H/\log D$: the same entropy with the fixed normaliser $D = 60$; Gini: the index of \citet{hurley2009} (higher is sparser, i.e.\ simpler). Seed spreads are below 0.02 for every entry.}
\end{table}

The $\log N_{\rm eff}$ column spans 0.84 to 0.94 and separates the models by a tenth. The two sparsity-invariant columns spread them over half the range and order them differently in one specific place. The $\log N_{\rm eff}$ normalisation places the two physics-informed models among the most complex (0.91 and 0.92), because their 16 to 21 non-zero entries are spread evenly and the normaliser is small. Both alternatives place them in the middle: their attributions are sparse in the basis, and a fixed-$D$ measure sees that. The two tabular models are the most complex under all three, and the two time-series models the simplest under $H/\log D$ and the \emph{sparsest} under the Gini index. The three measures thus agree for the models whose support is the full basis and differ for the models whose support is not, which is where the sparsity dependence enters. This is consistent with the recommendation of Paper~I to compare representations through $C_{\rm band}$. A full treatment of the complexity axis, including the band-aggregated variant and its interaction with the projection, is left to a later paper.
\FloatBarrier

\end{appendix}

\end{document}